\documentclass[11pt]{article}

\usepackage[a4paper,margin=1in]{geometry}
\usepackage[T1]{fontenc}
\usepackage[utf8]{inputenc}
\usepackage{lmodern}
\usepackage{amsmath,amssymb,amsthm,mathtools}
\usepackage{array}
\usepackage{booktabs}
\usepackage{longtable}
\newcolumntype{L}[1]{>{\raggedright\arraybackslash}p{#1}}
\usepackage{enumitem}
\usepackage{graphicx}
\usepackage{subcaption}
\usepackage{placeins}
\usepackage{xcolor}
\usepackage{aliascnt}
\usepackage{hyperref}

\usepackage[nameinlink,capitalize]{cleveref}

\hypersetup{
  colorlinks=true,
  linkcolor=blue!55!black,
  citecolor=blue!55!black,
  urlcolor=blue!55!black
}

\theoremstyle{plain}
\newtheorem{theorem}{Theorem}[section]
\newaliascnt{proposition}{theorem}
\newtheorem{proposition}[proposition]{Proposition}
\aliascntresetthe{proposition}
\newaliascnt{corollary}{theorem}
\newtheorem{corollary}[corollary]{Corollary}
\aliascntresetthe{corollary}
\newaliascnt{lemma}{theorem}
\newtheorem{lemma}[lemma]{Lemma}
\aliascntresetthe{lemma}

\theoremstyle{definition}
\newaliascnt{assumption}{theorem}
\newtheorem{assumption}[assumption]{Assumption}
\aliascntresetthe{assumption}
\newaliascnt{definition}{theorem}
\newtheorem{definition}[definition]{Definition}
\aliascntresetthe{definition}
\newaliascnt{question}{theorem}

\aliascntresetthe{question}
\newaliascnt{example}{theorem}
\newtheorem{example}[example]{Example}
\aliascntresetthe{example}
\newaliascnt{algorithm}{theorem}

\aliascntresetthe{algorithm}

\theoremstyle{remark}
\newaliascnt{remark}{theorem}

\aliascntresetthe{remark}
\crefname{proposition}{Proposition}{Propositions}
\Crefname{proposition}{Proposition}{Propositions}
\crefname{corollary}{Corollary}{Corollaries}
\Crefname{corollary}{Corollary}{Corollaries}
\crefname{lemma}{Lemma}{Lemmas}
\Crefname{lemma}{Lemma}{Lemmas}
\crefname{assumption}{Assumption}{Assumptions}
\Crefname{assumption}{Assumption}{Assumptions}
\crefname{definition}{Definition}{Definitions}
\Crefname{definition}{Definition}{Definitions}
\crefname{question}{Question}{Questions}
\Crefname{question}{Question}{Questions}
\crefname{example}{Example}{Examples}
\Crefname{example}{Example}{Examples}
\crefname{algorithm}{Algorithm}{Algorithms}
\Crefname{algorithm}{Algorithm}{Algorithms}
\crefname{remark}{Remark}{Remarks}
\Crefname{remark}{Remark}{Remarks}

\newcommand{\corr}[1]{#1}

\newcommand{\R}{\mathbb{R}}

\newcommand{\E}{\mathbb{E}}
\newcommand{\Pp}{\mathbb{P}}

\newcommand{\cI}{\mathcal{I}}
\newcommand{\cP}{\mathcal{P}}
\newcommand{\cQ}{\mathcal{Q}}

\newcommand{\cU}{\mathcal{U}}

\newcommand{\bbF}{\mathbb{F}}
\newcommand{\bbQ}{\mathbb{Q}}
\newcommand{\Id}{\mathrm{Id}}

\newcommand{\supp}{\operatorname{supp}}
\newcommand{\argmin}{\operatorname*{arg\,min}}
\newcommand{\argmax}{\operatorname*{arg\,max}}
\newcommand{\norm}[1]{\left\lVert #1\right\rVert}
\newcommand{\abs}[1]{\left\lvert #1\right\rvert}
\newcommand{\inner}[2]{\left\langle #1,#2\right\rangle}

\newcommand{\iK}{\iota_K}
\DeclareMathOperator{\ED}{ED}
\newcommand{\new}[1]{#1}
\newenvironment{newtext}{}{}
\newcommand{\nEcgPatients}{6{,}760}
\newcommand{\nEcgBasis}{500}
\newcommand{\nEcgTrain}{2{,}000}
\newcommand{\nEcgVal}{1{,}000}

\newcommand{\nEcgT}{128}
\newcommand{\nEcgK}{4}
\newcommand{\nEcgKmin}{16}
\newcommand{\nEcgFullTol}{0.17}
\newcommand{\nEcgVarK}{68.8}
\newcommand{\nEcgStabK}{0.94}
\newcommand{\nEcgStabFull}{0.84}
\newcommand{\nEcgStabKmin}{0.86}
\newcommand{\nEcgKThird}{4}

\newcommand{\nEcgDepthCorThird}{0.90}

\newcommand{\nEcgStabOosK}{0.94}
\newcommand{\nEcgStabOosFull}{0.82}
\newcommand{\nGaitHC}{62}
\newcommand{\nGaitA}{250}
\newcommand{\nGaitK}{354}
\newcommand{\nGaitH}{266}
\newcommand{\nGaitC}{215}
\newcommand{\nGaitPerm}{9{,}999}
\newcommand{\nGaitReps}{300}
\newcommand{\nGaitMbdKnee}{0.029}
\newcommand{\nGaitKhat}{2}
\newcommand{\nGaitPowerMeanK}{1.0}
\newcommand{\nGeoRho}{0.6}
\newcommand{\nGeoEps}{0.5}
\newcommand{\nGeoKn}{3}
\newcommand{\nGeoErrKnSmall}{0.0265}
\newcommand{\nGeoErrKnLarge}{0.0079}
\newcommand{\nGeoReps}{50}
\newcommand{\nGeoKminLarge}{5.7}
\newcommand{\nGeoErrKminLarge}{0.0061}
\newcommand{\nGeoErrBestLarge}{0.0057}
\newcommand{\nGeoKbestLarge}{4}
\newcommand{\nGeoKtolLarge}{2.0}
\newcommand{\nGeoErrKtolLarge}{0.0172}
\newcommand{\nCheckErrDiff}{0.005}
\newcommand{\nCheckKDiff}{0.34}
\newcommand{\nCheckReps}{100}
\newcommand{\nCheckQuantDiff}{0.012}

\usepackage[ backend=biber, style=numeric, sorting=nyt, giveninits=true, uniquename=init, maxbibnames=99 ]{biblatex}
\DeclareNameAlias{author}{family-given}
\renewrobustcmd*{\bibinitdelim}{}
\DeclareDelimFormat[bib]{multinamedelim}{\addcomma\space} \DeclareDelimFormat[bib]{finalnamedelim}{%
  \ifnumgreater{\value{liststop}}{2}{\finalandcomma}{}%
  \addspace\bibstring{and}\space}
\DeclareFieldFormat[article]{title}{#1}
\DeclareFieldFormat[article]{pages}{#1}
\DeclareBibliographyDriver{article}{%
  \usebibmacro{bibindex}%
  \usebibmacro{begentry}%
  \usebibmacro{author/translator+others}%
  \setunit{\addspace}%
  \printtext[parens]{\printdate}%
  \setunit{\addperiod\space}%
  \printfield{title}%
  \setunit{\addperiod\space}%
  \printfield{journaltitle}%
  \setunit{\addspace}%
  \printfield{volume}%
  \iffieldundef{number} {} {\printtext[parens]{\printfield{number}}}%
  \setunit{\addcomma\space}%
  \printfield{pages}%
  \usebibmacro{finentry}%
  }

\DeclareBibliographyDriver{book}{%
  \usebibmacro{bibindex}%
  \usebibmacro{begentry}%
  \usebibmacro{author/editor+others/translator+others}%
  \setunit{\addspace}%
  \printtext[parens]{\printdate}%
  \setunit{\addperiod\space}%
  \printfield[title]{title}%
  \setunit{\addperiod\space}%
  \printlist{publisher}%
  \usebibmacro{finentry}%
}

\DeclareBibliographyDriver{misc}{%
  \usebibmacro{bibindex}%
  \usebibmacro{begentry}%
  \usebibmacro{author/translator+others}%
  \setunit{\addspace}%
  \printtext[parens]{\printdate}%
  \setunit{\addperiod\space}%
  \printfield{title}%
  \iffieldundef{note} 
    {} 
    {%
    \setunit{\addperiod\space}%
    \printfield{note}%
    }%
  \iffieldundef{eprint} 
    {} 
    {%
    \setunit{\addperiod\space}%
    \usebibmacro{eprint}%
    }%
  \usebibmacro{finentry}%
}

\title{Projection Methods for Transport-Based Quantiles in Hilbert Spaces}

\author{
Eustasio del Barrio\thanks{
IMUVa,
Universidad de Valladolid, Spain.
\texttt{eustasio.delbarrio@uva.es}}
\and
Alberto Gonz\'alez-Sanz\thanks{
Department of Statistics,
Columbia University, USA.
\texttt{ag4855@columbia.edu}}
\and
Hristo Inouzhe Valdes\thanks{
Department of Mathematics,
Universidad Aut\'onoma de Madrid, Spain.
\texttt{hristo.inouze@uam.es}}
}

\date{December 4, 2026\\[1.5ex]}

\begin{document}
\maketitle

\begin{abstract}
We develop a projection method for computing transport-based quantiles
of functional observations. The method projects the data and a fixed
Hilbert-space reference measure onto the same finite-dimensional
subspaces and solves an optimal assignment problem. We establish
mean-square convergence of the population distribution and quantile
maps and consistency of the empirical ranks. Under Lipschitz and
strong monotonicity assumptions, we obtain bounds for the errors of
empirical ranks and quantiles. These bounds \new{separate the projection,
sampling and reference-grid errors and show the role of the basis.
Under geometric decay of the coefficients, they give a rate for every
projection dimension that grows at least like $\sqrt{\log n}$.} We also study bases estimated by
functional principal component analysis on an independent sample.
A validation criterion selects the projection dimension by comparing
estimated ranks with a common reference distribution. We give a
finite-sample bound for this criterion and prove consistency at a
fixed observation resolution. Numerical experiments examine the
selection rule, the effect of the basis, and two-sample tests based
on the projected ranks. The results provide a practical approximation
of Hilbertian transport-based quantiles with statistical guarantees.
\end{abstract}

\section{Introduction}
\label{sec:intro}

Functional data analysis provides a statistical framework for studying
observations taking the form of functions, including curves, surfaces,
and images. Such data arise in biomedical imaging, longitudinal studies,
environmental monitoring, and economics
\cite{RamsaySilverman2005,FerratyVieu2006,WangChiouMuller2016}.

Quantiles are fundamental to nonparametric and semiparametric statistical
analysis. In one dimension, they provide a natural description of
distributions and underlie a broad range of procedures based on ranks.
Their extension to multivariate data, however, is far from
straightforward: unlike the real line, $\mathbb R^d$ has no canonical
ordering when $d\geq2$. Several competing notions have been proposed,
but a measure-transportation construction developed by Hallin and
coauthors \cite{Hallin2021AOS} provides multivariate quantiles together
with empirical ranks and signs possessing the essential properties of
their univariate counterparts. These include characterization of the
underlying probability distribution, equivariance under rotations,
consistency, and, crucially for distribution-free inference, exact
distribution-freeness and maximal ancillarity of the empirical ranks
and signs; see \cite{Hallin2026Survey} for a recent discussion of
population quantile concepts.

We use the term \emph{transport-based quantiles}, as in
\cite{AvellaMedinaGonzalezSanz2026}, to emphasize the construction's
basis in McCann's celebrated theorem \cite{McCann1995}.
More precisely, let $\mu$ be a probability measure on $\mathbb R^d$
that is absolutely continuous with respect to Lebesgue measure.
The transport-based quantile map $Q_{P,\pm}$ of a probability
measure $P$ is the $\mu$-almost everywhere unique gradient of
a convex function satisfying
\begin{equation}\label{eq:transport-quantile}
    (Q_{P,\pm})_\#\mu=P,
    \qquad\text{or, equivalently,}\qquad
    Q_{P,\pm}(U)\sim P\quad\text{for }U\sim\mu.
\end{equation}
The construction of \cite{Hallin2021AOS} uses a rotationally
symmetric reference measure $\mu$; the properties of quantile
regions therefore depend on the reference measure and are not
automatic for arbitrary $\mu$.

Prior to these developments, multivariate observations were commonly
ordered through statistical depths or alternative quantile concepts,
notably spatial (or geometric) quantiles \cite{Chaudhuri1996}.
Some of these constructions characterize probability distributions:
this was established for spatial distribution functions in Euclidean
spaces by \cite{Konen2025PDE} and, more generally, for spatial depths
and quantiles in Hilbert spaces by \cite{GonzalezSanzKonen2026}.
They do not, however, generally yield distribution-free empirical
ranks without further calibration. Thus, while depth is a useful
tool for describing centrality and ordering multivariate observations,
it does not per se provide the full inferential structure of
univariate quantiles and ranks; see also \cite{Hallin2026Survey}.

If extending quantiles beyond the real line is already nontrivial,
the problem becomes a fortiori more delicate in infinite-dimensional
spaces. Functional depth and spatial quantiles have long provided one
approach to ordering functional observations
\cite{ChakrabortyChaudhuri2014,LopezPintadoRomo2009}, but the
distribution-freeness issue persists, mutatis mutandis.
A natural alternative is to extend the measure-transportation
construction to a separable Hilbert space $H$. Here a further obstacle
arises: there is no nontrivial locally finite, translation-invariant
analogue of Lebesgue measure in infinite dimension
\cite{HuntSauerYorke1992}. One therefore needs to specify a suitable
probability reference measure, with regularity conditions preventing
concentration on sets that obstruct the existence or uniqueness of
a map defined as the gradient of a convex function.
Gonz\'alez-Sanz, Hallin, and Sen
\cite{GonzalezSanzHallinSen2023Arxiv} established an
infinite-dimensional extension of McCann's theorem under appropriate
assumptions, thereby providing a foundation for transport-based
quantiles in Hilbert spaces. Their construction also leads to
statistical applications, including rank-based hypothesis testing,
and opens the way to the development of nonparametric methods
for functional observations.

While the population-level construction of
\cite{GonzalezSanzHallinSen2023Arxiv} provides a satisfactory notion
of quantiles in Hilbert spaces, their computation from functional
observations requires a finite-dimensional approximation.
In functional data analysis, observations typically consist of
curves evaluated on a finite grid. Statistical procedures are
therefore carried out using a finite-dimensional representation
in $\mathbb R^K$, where $K$ is the number of retained coefficients.
This number may be much smaller than the number of recorded values.
This raises a natural question: how can one construct quantiles
in $\mathbb R^K$ that retain the properties required for
distribution-free inference while providing consistent estimators
of the Hilbertian transport-based quantiles as the sample size
and projection dimension increase?

A natural approach is to use the spherical uniform distribution
in each $\R^K$, obtained from an independent uniform direction
and uniform radius on $[0,1]$. Its second moment along any fixed
coordinate is $1/(3K)$, so its marginal distributions on any fixed
number of coordinates converge to a point mass at zero
(\cref{thm:naive-degenerate-main}). This is consistent with the
absence of a nontrivial spherically symmetric probability measure
on $H$, discussed in
\cite[Section~4.1]{GonzalezSanzHallinSen2023Arxiv}.

We instead start with a probability measure $\mu$ on $H$ with
bounded support and consider its finite-dimensional projections
$\mu_K:=\Pi_K\#\mu$. Here $\Pi_K:H\to\R^K$ gives the first $K$
coefficients in a fixed complete orthonormal basis of $H$.
We refer to the resulting sequence of finite-dimensional optimal
transport problems as a \emph{projection sieve}. Two possible
choices, introduced by \cite{GonzalezSanzHallinSen2023Arxiv},
are the \emph{cubic} reference, constructed from independent
uniform coordinates with decreasing amplitudes, and the
\emph{ball} reference, constructed from a Gaussian direction
(see \cref{subsec:pullback}). These references are coherent:
each $\mu_K$ is a projection of the same measure $\mu$.
After embedding the projected measures back into $H$, they
converge to $\mu$. Moreover, the projected population rank maps
can be regarded as optimal transport maps on $H$ with fixed
source measure $P$ and target measures converging to $\mu$.
Consistency can therefore be established from the stability
of optimal transport maps under convergence of their marginals.

This leads to two related questions: convergence of the population
rank and quantile maps under projection, and consistency of their
empirical counterparts. For computation, one must also choose
the basis and the projection dimension. Increasing $K$ improves
the representation of the curves, while the estimation error
depends on the dimension of the optimal assignment problem.
Our aim is to justify this projection method\new{, to state what its
error bounds say about $K$, and to choose $K$ from data}.

\begin{figure}[t]
\centering
\includegraphics[width=\textwidth]{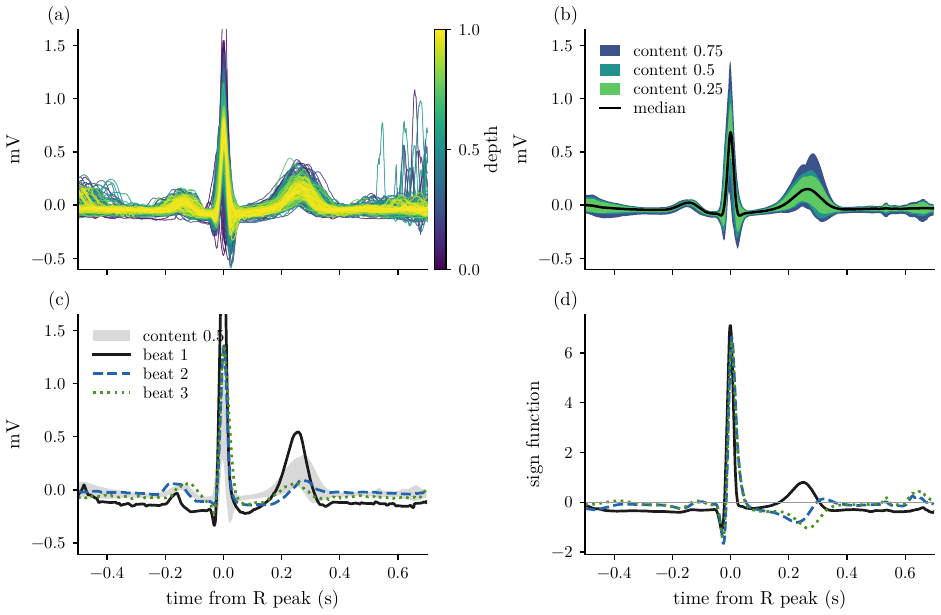}
\caption{Healthy heartbeats (PTB-XL, lead II, $\nEcgTrain$ patients, ball reference, $K=\nEcgK$ chosen by
validation). (a) Beats \new{shaded} by depth (300 shown).
(b) Empirical quantile regions of content $0.25$, $0.5$ and $0.75$ (pointwise envelopes of the $K$-coefficient
reconstructions of the beats they contain) and the median curve. (c) The three most outlying beats over the region
of content $0.5$. (d) Their sign functions.}
\label{fig:ecg}
\end{figure}

\Cref{fig:ecg} illustrates our method for  median heartbeats of lead II\footnote{Lead II is a standard
electrocardiogram (ECG) lead that records the electrical potential
difference between the left leg and the right arm. A median heartbeat
is a representative waveform obtained by aligning successive heartbeats
and taking their pointwise median, thereby reducing measurement noise
and beat-to-beat variability.} of $\nEcgTrain$ healthy
patients of the PTB-XL database, represented by their first $K=\nEcgK$ functional principal components, with $K$
chosen by the validation rule of \cref{subsec:tuning} (details in \cref{subsec:real-ecg}). Each beat is assigned a
rank in the unit ball of $\R^K$. Its distance to the center gives a depth (panel a): typical beats are \new{light},
beats far from the bulk are dark. Its direction, the sign, mapped back to time, shows where an outlying beat
departs from the bulk (panels c and d). Inverting the assignment gives quantile regions of prescribed content,
which are sets of observed beats (panel b). At the chosen $K$ the ranks are exactly distribution-free, and as $n$
and $K$ grow they estimate the Hilbertian ranks of \cite{GonzalezSanzHallinSen2023Arxiv}.

\begin{figure}[t]
\centering
\includegraphics[width=\textwidth]{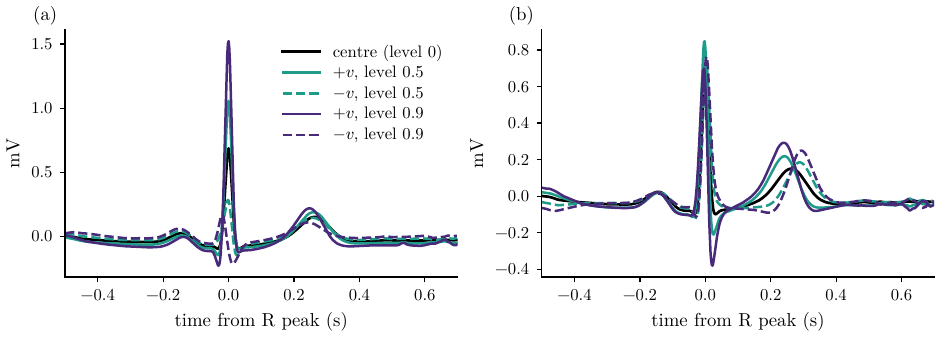}
\caption{{Quantile curves of the heartbeats of \cref{fig:ecg} along the first (a) and second (b) coordinate
directions $v$ of the reference: the curve at the center of the reference (black), and the curves at reference
levels $0.5$ and $0.9$ in the direction $v$ (solid) and $-v$ (dashed). The level of a curve is the content of the
smallest central region containing it.}}
\label{fig:directions}
\end{figure}

The projection also makes the quantile map usable as a function of the reference point. In $\R^K$ the reference
gives every radius a known content, and the assignment, extended continuously between grid points, can be
evaluated at any point of the reference ball. With the FPCA basis, the $k$th coordinate of the reference is paired
with the $k$th principal component of the beats, so moving outward along a coordinate direction displays mainly
that mode of variation, at a known level of centrality. \Cref{fig:directions} follows the first two: moving along
the first mainly raises or lowers the R wave, the sharp peak produced by the electrical activation of the
ventricles; moving along the second mainly changes the size and timing of the T wave, which reflects their
electrical recovery before the next beat. Each curve carries the level of the central region on whose boundary it
lies.

\subsection{Contributions}

Our main contributions are as follows. We first establish
mean-square convergence of the population rank and quantile
maps to their Hilbertian counterparts, together with local
convergence under the stated support and compactness conditions
(\cref{thm:sieve-convergence-main,prop:integrated-main}).
We also prove consistency of the empirical ranks obtained by
optimal assignment, without imposing regularity assumptions
on the transport potentials (\cref{thm:diagonal-main}).
The same result covers an extension of the estimated rank map
to new observations, defined through a convex potential
of the assignment problem.

Under Lipschitz and strong monotonicity assumptions on the
projected population maps, we obtain quantitative bounds
for the errors of empirical ranks and quantiles
(\cref{thm:quantitative-sieve-main}).
These bounds separate the projection, sampling, and reference-grid
errors. Under geometric decay of the coordinate second moments
and uniform control of the regularity constants, they give
explicit rates (\cref{cor:geometric-rates}). \new{Because projections
do not increase Wasserstein distances, the sampling and grid
terms of these rates do not depend on $K$. The rate therefore
holds for every $K_n\ge\lceil\sqrt{\log n}\rceil$: the bounds say
how fast $K$ must grow, not where to stop. At a fixed sample size,
however, the error does depend on $K$ (\cref{tab:quantile-errors}),
and we choose $K$ from data.}
The choice of basis is central to these bounds, since it
determines the decay of the projection error.
We therefore study a basis estimated by functional principal
component analysis (FPCA) on an independent sample of size $n_0$.
For simple covariance eigenvalues, this preserves the
finite-sample distribution-free properties. At fixed $K$,
the Wasserstein error of the projected data distribution,
after alignment of the eigenfunction signs, is
$O_P(n_0^{-1/2})$ under a finite-fourth-moment assumption
(\cref{prop:estimated-basis-main}).

We then address the empirical choice of the projection dimension.
Using an independent validation sample, we compare the
distributions of the estimated ranks with a common reference
measure in the space of the discretized observations.
We establish a finite-sample bound for this criterion and
consistency of the selected map at a fixed observation resolution,
provided that the candidate set contains a consistent estimator
(\cref{thm:dimension-selection}).
We also consider a tolerance rule that selects the smallest
dimension whose criterion is sufficiently close to the minimum.
The numerical experiments examine these rules together with
the effect of the basis.

As an application, we study two-sample tests based on the
resulting pooled ranks. Under the assumptions of
\cref{prop:rt-df-main}, these tests are exactly distribution-free
for every $K$, including when the basis is estimated from
the pooled sample by a permutation-invariant rule.
For a deterministic basis and coherent references, their
population separation converges to a strictly positive
Hilbertian limit under the alternative. With reference grids
approximating the fixed measure on $H$, we also establish
consistency as the sample size and projection dimension
increase (\cref{thm:rt-coherent}).
{These results apply to every reference with bounded support that gives no mass to Lipschitz hypersurfaces (\cref{ass:reference}), including the cubic and ball references and two families that contain them (\cref{prop:reference-families}).}

The numerical experiments illustrate the role of the projection
dimension and the basis. For the affine model with $n=128$,
the mean relative squared error of the empirical quantiles
decreases from $0.367$ at $K=1$ to $0.193$ at $K=4$, and
increases to $0.226$ at $K=8$ (\cref{tab:quantile-errors}).
Thus retaining more coordinates can increase the total error
at a fixed sample size. The choice of basis has a similar
effect: in the affine model with $n=128$ and $K=1$, the
relative rank error is $0.366$ in the ordered basis and
$0.990$ when the basis order is reversed
(\cref{tab:basis-comparison}).
The selection experiments compare direct minimization of
the validation criterion with the tolerance rule, using
both a fixed basis and an independently estimated FPCA basis
(\cref{tab:selection-K}).
Additional experiments examine the finite-sample performance
of the rank tests (\cref{tab:rank-tests-K64}).

 On heartbeats, the validation rule keeps $\nEcgK$ of $\nEcgT$ coefficients, and the
extra coefficients \new{barely improve the fit to the reference and} make the ordering depend on the reference grid; on gait, the rank test separates healthy
from pathological gait where tests based on depth alone do not \new{reject at the $1\%$ level; an energy test on the curves,
which uses no transport, also separates them} (\cref{sec:real-data}). All computations use the
Python package \texttt{hilbertquantiles}.

\subsection{Prior work}
\label{subsec:intro-prior-work}

Finite-dimensional approximations of optimal transport in Hilbert
spaces go back to
\cite{CuestaAlbertosMatran1989,AmbrosioGigliSavare2008}.
More recently, transport maps between distributions of curves
have been estimated using regularized Hilbert--Schmidt operators
\cite{ZhuEtAl2024}, truncated bases under smoothness assumptions
\cite{PonnopratImaizumi2025}, and cylindrical approximations
from paired data \cite{JinChanGhosh2026}.
Our problem differs in that the distribution and quantile maps
are defined relative to a prescribed reference measure,
whose behavior under projection is central to the construction.
We study the approximation of these maps and the empirical
choice of the projection dimension.
The statistical literature on functional depths and spatial ranks
\cite{FraimanMuniz2001,CuevasFebreroFraiman2007,GijbelsNagy2017,
ChakrabortyChaudhuri2015,ChowdhuryChaudhuri2019},
and on functional two-sample testing
\cite{LiuSingh1993,CuestaAlbertosFraimanRansford2006,WynneDuncan2022},
provides complementary approaches. The distinction here is
the exact distribution-freeness of the empirical transport-based
ranks, together with their connection to a population quantile
map on $H$.

\begin{newtext}
The closest work is \cite{GonzalezSanzHallinSen2023Arxiv}. It defines the Hilbertian maps, the cubic and ball
references and the empirical ranks, proves that the ranks are exactly distribution-free, and gives a two-sample test
with its consistency. There, the empirical ranks come from an assignment in $H$. We add what is needed to compute
them from curves stored as finitely many coefficients: convergence and error bounds as the number of coefficients
grows, estimated bases, a data-driven choice of that number, and references beyond the cubic and ball ones.
Transport-based ranks have also been used in permutation tests for functional data
\cite{HlavkaHlubinkaHudecova2025,HudecovaHlubinkaHlavka2025}; there they rank vectors of test statistics computed
from the curves, not the curves themselves.
\end{newtext}

\subsection{Organization of the paper}
\label{subsec:intro-organization}

The remainder of the paper is organized as follows.
\Cref{sec:background} recalls the construction of transport-based
quantiles in Euclidean and Hilbert spaces.
\Cref{sec:naive-sieve} introduces the projection method,
the coherent reference measures, and the empirical estimators.
\Cref{sec:sample-level} establishes convergence of the population
maps and consistency of their empirical estimators. It also
provides quantitative error bounds, studies the choice and
estimation of the basis, and gives the application to
two-sample testing.
\Cref{subsec:tuning} considers the empirical selection of
the projection dimension.
Numerical results are presented in \cref{sec:illustration}{, and \cref{sec:real-data} applies the method to
heartbeats and gait}.
All proofs and additional numerical experiments are collected
in the \new{appendices}.
\section{Transport-based quantiles in
\texorpdfstring{$\R^d$}{Rd} and Hilbert spaces}
\label{sec:background}

We recall the construction of transport-based distribution and quantile maps in Euclidean and Hilbert spaces. We use the terminology \emph{transport-based quantiles} of \cite{AvellaMedinaGonzalezSanz2026}.

\subsection{Transport-based quantiles in Euclidean spaces}

Let $P$ be a probability measure on $\R^d$ that is absolutely continuous with respect to Lebesgue measure. Following \cite{Hallin2021AOS}, denote by $U_d$ the spherical uniform distribution on the unit ball $\mathbb B_d$, defined as the law of $RV$, where $R\sim\mathrm{Unif}(0,1)$, $V$ is uniform on $\mathbb S^{d-1}$, and $R$ and $V$ are independent. McCann's theorem \cite{McCann1995} yields a $P$-almost everywhere unique gradient of a convex function $\varphi$ satisfying $(\nabla\varphi)_\#P=U_d$. The transport-based distribution function is $F_{P,\pm}:=\nabla\varphi$, and the transport-based quantile map is $Q_{P,\pm}:=\nabla\varphi^*$, with $(Q_{P,\pm})_\#U_d=P$. The maps are unique almost everywhere with respect to their source measures and are inverse to one another almost everywhere. In particular, $Q_{P,\pm}(U)\sim P$ for $U\sim U_d$.

For $F_{P,\pm}(x)\ne0$, the radial rank and sign of $x$ are $\norm{F_{P,\pm}(x)}$ and $F_{P,\pm}(x)/\norm{F_{P,\pm}(x)}$. If $X\sim P$, \new{$\norm{F_{P,\pm}(X)}$} and $F_{P,\pm}(X)/\norm{F_{P,\pm}(X)}$ are independent, with distributions $\mathrm{Unif}(0,1)$ and uniform on $\mathbb S^{d-1}$, respectively. Images under $Q_{P,\pm}$ of nested reference regions define transport-based quantile regions; see \cite{Hallin2021AOS}.

For iid observations $X_1,\ldots,X_n\sim P$, let $u_1,\ldots,u_n$ be distinct deterministic points whose empirical measure approximates $U_d$. The empirical ranks are obtained from the optimal assignment
\begin{equation}\label{eq:prelim-empirical-assignment}
    \widehat\sigma\in\argmin_{\sigma\in\mathfrak S_n}
    \sum_{i=1}^n\norm{X_i-u_{\sigma(i)}}^2,
    \qquad F_{\pm}^{(n)}(X_i):=u_{\widehat\sigma(i)}.
\end{equation}
The empirical transport-based quantile map is given by the inverse assignment on the grid. Absolute continuity of $P$ and distinctness of the grid points ensure almost sure uniqueness of $\widehat\sigma$. The assigned grid points are uniformly distributed over their $n!$ permutations, independently of $P$. Exact distribution-freeness, maximal ancillarity, and the Glivenko--Cantelli property are established in \cite{Hallin2021AOS}. Earlier multivariate constructions based on optimal transport maps were introduced by \cite{Chernozhukov2017MK}. The construction of \cite{GhosalSen2022AOS} allows other reference measures and uses semi-discrete optimal transport and convex conjugation to define the empirical maps; that work also provides convergence rates.

\subsection{Transport-based quantiles in Hilbert spaces}
\label{def:app-lipschitz-hypersurface}

Let $H$ be a separable infinite-dimensional Hilbert space, with inner product $\inner{\cdot}{\cdot}$ and norm $\norm{\cdot}$. The Hilbertian construction uses a fixed reference probability measure
and a condition on Lipschitz hypersurfaces in place of absolute
continuity with respect to Lebesgue measure.

A \emph{Lipschitz hypersurface} is a set of the form $\{z+\tau(z)v:z\in v^\perp\}$, where $v\in H$ is a unit vector and $\tau:v^\perp\to\R$ is Lipschitz. Write $\cP(H)$ for the Borel probability measures on $H$ and, for $p\ge1$, let $\cP_p(H)$ be the measures with finite $p$th moment. Throughout this paper, $\cP^\ell(H)$ denotes the measures in $\cP_2(H)$ assigning zero mass to every Lipschitz hypersurface. This incorporates the second-moment assumption used in our asymptotic results; the Hilbert-space extension of McCann's theorem in \cite{GonzalezSanzHallinSen2023Arxiv} requires no moment assumption. We write $\Pi(P,Q)$ for the couplings of $P,Q\in\cP_p(H)$ and use the $p$-Wasserstein distance
\[
    W_p(P,Q):=\left(\inf_{\pi\in\Pi(P,Q)}
      \int_{H\times H}\norm{x-y}^p\,d\pi(x,y)\right)^{1/p}.
\]

Fix a boundedly supported reference measure $\mu\in\cP^\ell(H)$. The extension of McCann's theorem obtained by \cite{GonzalezSanzHallinSen2023Arxiv} gives the following population objects.

\begin{definition}[Hilbertian transport-based distribution and quantile maps]
\label{def:ghs-rank}
For $P\in\cP^\ell(H)$, the \emph{transport-based quantile map} $\bbQ_P:=\nabla\psi$ is the $\mu$-almost everywhere unique gradient of a convex function such that
$    (\bbQ_P)_\#\mu=P.$ 
The \emph{transport-based distribution function} $\bbF_P:=\nabla\psi^*$ satisfies
$    (\bbF_P)_\#P=\mu.$ 
The two maps are inverse to one another almost everywhere with respect to $\mu$ and $P$, and are understood as Borel versions of these gradients.
\end{definition}

The existence and uniqueness results of \cite[Theorem~2.3 and Lemma~4.3]{GonzalezSanzHallinSen2023Arxiv} imply that $\bbF_P$ and $\bbQ_P$ are uniquely defined $P$-almost everywhere and $\mu$-almost everywhere, respectively, under the assumptions of the definition. In particular, $\bbQ_P(U)\sim P$ for $U\sim\mu$. The convex potential $\widetilde\psi:=\psi^*$ of $\bbF_P$ can be chosen globally Lipschitz, with Lipschitz constant bounded by $\sup\{\norm y:y\in\operatorname{cl}\operatorname{co}(\supp\mu)\}$. The extension of the quantile construction to probability measures outside $\cP^\ell(H)$, including the conditions for uniqueness when the target has unbounded support, is discussed in \cite{GonzalezSanzHallinSen2023Arxiv}.

\subsection{Empirical ranks and inference in Hilbert spaces}

For $P\in\cP^\ell(H)$, consider iid observations $X_1,\ldots,X_n\sim P$ and distinct deterministic grid points $u_1,\ldots,u_n\in H$. \corr{Write $\mathfrak S_n$ for the group of permutations of $\{1,\ldots,n\}$.} The empirical ranks of \cite{GonzalezSanzHallinSen2023Arxiv} are determined by minimizing
\begin{equation}\label{eq:prelim-hilbert-assignment}
    \sum_{i=1}^n\norm{X_i-u_{\sigma(i)}}^2,
    \qquad \sigma\in\mathfrak S_n.
\end{equation}
The optimal assignment is almost surely unique and the assigned grid points are uniformly distributed over all permutations of the grid. In particular, the empirical ranks are exactly distribution-free and maximal ancillary \cite[Lemma~4.1]{GonzalezSanzHallinSen2023Arxiv}.

Images of reference regions under $\bbQ_P$ define transport-based quantile regions and contours \cite[Section~4.5]{GonzalezSanzHallinSen2023Arxiv}. \corr{The same paper also introduced an exactly distribution-free two-sample test based on pooled ranks and established its consistency under assumptions that are automatically satisfied by the boundedly supported references considered in the present paper.} 

For functional observations recorded on a finite grid, we consider projections onto increasing finite-dimensional subspaces of $H$, together with projections of a fixed reference measure $\mu$. We call this construction a \emph{projection sieve}. The objective is to recover $\bbF_P$ and $\bbQ_P$ from finite-dimensional optimal transport maps while preserving the finite-sample distribution-freeness of empirical ranks. \corr{A key difficulty is that the sequence of spherical uniform distributions on the unit balls of $\mathbb R^K$ does not arise as the projections of any nondegenerate probability measure on $H$. This motivates the use of coherent reference measures in \cref{sec:naive-sieve}.}

\section{Projection methods and coherent reference measures}
\label{sec:naive-sieve}
We begin with the construction based on the spherical uniform reference in each finite-dimensional space. It yields exactly distribution-free ranks for every fixed dimension, but does not define a nondegenerate reference measure on $H$ as the dimension increases.

\subsection{Projections}
\label{subsec:geometry}

Let $P\in\cP^\ell(H)$, and let $X_1,\ldots,X_n$ be iid with law $P$.
Fix a complete orthonormal basis $(e_k)_{k\ge1}$ of $H$.
For $K\ge1$, write
$\Pi_Kx=(\inner{x}{e_1},\ldots,\inner{x}{e_K})$ and
$\iK z=\sum_{k=1}^Kz_ke_k$.
Then \corr{$\iK$ is the adjoint of $\Pi_K$, that is, $\iK=\Pi_K^*$,} and
\begin{equation}\label{eq:iota-isometry}
    \norm{\iK z}_H=\norm z_{\R^K},\qquad z\in\R^K.
\end{equation}
Set $P_K:=\Pi_K\#P$ and $Z_i^{(K)}:=\Pi_KX_i$.
The inverse image of a Lipschitz hypersurface under $\Pi_K$ is a
Lipschitz hypersurface in $H$. Thus $P_K\in\cP^\ell(\R^K)$.

\subsection{Coherent reference measures}
\label{sec:ghs-adapt}
\label{subsec:pullback}

\corr{We say that a family $\{\mu_K\}_{K\geq 1}$, where $\mu_K\in\mathcal{P}^\ell(\mathbb{R}^K)$, is coherent if there exists $\mu\in\mathcal{P}^\ell(H)$ such that $\mu_K=\Pi_K\#\mu$ for each $K\geq 1$.} If $\{\mu_K\}_{K\geq 1}$ is coherent with respect to a boundedly supported reference measure $\mu\in\cP^\ell(H)$, then,  for $U\sim\mu$,
\begin{equation}\label{eq:reference-projection}
    W_2^2(\iK\#\mu_K,\mu)
    \le\E\norm{U-\iK\Pi_KU}^2\longrightarrow0.
\end{equation}
\corr{The self-consistency condition \eqref{eq:reference-projection} is a minimal requirement for the consistent reconstruction of a probability measure on $H$ from its finite-dimensional quantile functions. Without coherence, the finite-dimensional references may correspond to mutually incompatible transport problems, making it impossible to interpret the resulting sequence of transport maps as approximations of a single Hilbertian transport map.}

The results of \cref{sec:sample-level,subsec:tuning} require the following assumptions on the reference.

\corr{
\begin{assumption}[Reference measure] \label{ass:reference} 
The reference measure \new{$\mu\in\cP^\ell(H)$} has bounded support.
\end{assumption} 
Let $U\sim \mu$. Relative to the fixed basis $(e_k)_{k\ge1}$, write \[ U=\sum_{k\ge1}\xi_ke_k. \] 
\begin{assumption}[Sign invariance] \label{ass:sign-invariance} The law of $(\xi_k)_{k\ge1}$ is invariant under coordinatewise changes of sign. \end{assumption}}

Two families of references satisfy \corr{these assumptions}.

\begin{proposition}%
\label{prop:reference-families}
\corr{The following coefficient constructions produce references satisfying} \cref{ass:reference}.
\begin{enumerate}[label=(\roman*)]
\item \emph{Product references:} $\xi_k=\lambda_kV_k$, where $\lambda_k>0$, $\sum_k\lambda_k^2<\infty$, and
$V_1,V_2,\ldots$ are independent, each with a density on $[-1/2,1/2]$. We observe that the support of $\mu$ lies in the compact Hilbert cube
$\mathcal C_\lambda:=\{\sum_{k\ge1}x_ke_k:|x_k|\le\lambda_k/2\}$. \cref{ass:sign-invariance} holds when every $V_k$
is symmetric. 
\item \emph{Radial references:} $\xi_k=R\sqrt{\varsigma_k}Z_k/(\sum_{j\ge1}\varsigma_jZ_j^2)^{1/2}$, where
$\varsigma_k>0$, $\sum_k\varsigma_k<\infty$, the $Z_k$ are independent standard Gaussian, and $R$ is independent
of $(Z_k)$ with a density on $[0,1]$. \cref{ass:sign-invariance} always holds.
\end{enumerate}
\end{proposition}

The choice of coordinate or radial law shapes the quantile regions. The two references of
\cite{GonzalezSanzHallinSen2023Arxiv}, described next, are the members with uniform $V_k$ and with uniform $R$
(the latter in an eigenbasis of the covariance of its Gaussian direction).
Both belong to $\cP^\ell(H)$,
and hence $\mu_K\in\cP^\ell(\R^K)$ for every $K$.

\begin{enumerate}
    \item \emph{Cubic reference.}
    Let $\lambda_k>0$ satisfy $\sum_{k\ge1}\lambda_k^2<\infty$,
    and let $(V_k)_{k\ge1}$ be independent
    $\mathrm{Unif}(-1/2,1/2)$ random variables.
    The centered cubic reference is the law
    $\mu^{\mathrm{cub}}:=\mathcal L(U^{\mathrm{cub}})$, where
    \begin{equation}\label{eq:prelim-cubic}
        U^{\mathrm{cub}}:=\sum_{k\ge1}\lambda_kV_ke_k.
    \end{equation}
    Its support is the compact Hilbert cube
    $\mathcal C_\lambda
    :=\{\sum_{k\ge1}x_ke_k:|x_k|\le\lambda_k/2\}$,
    and
    $\mu_K^{\mathrm{cub}}
    =\bigotimes_{k=1}^K
    \mathrm{Unif}(-\lambda_k/2,\lambda_k/2)$.
    The centered reference is invariant under changes of sign of the
    basis elements.
    \item \emph{Ball reference.}
    Let $\zeta$ be a centered Gaussian random element of $H$
    with injective covariance operator $C$. By Fernique’s integrability theorem $\zeta$ has a finite second moment; hence its covariance operator is trace class (see \cite{LedouxTalagrand1991}, chapter 3). Let $R\sim\mathrm{Unif}(0,1)$ be independent of $\zeta$.
    The ball reference is
    $\mu^{\mathrm{ball}}:=\mathcal L(U^{\mathrm{ball}})$,
    where $U^{\mathrm{ball}}:=R\zeta/\norm\zeta$.
    Its support is the closed unit ball of $H$.
    If $(e_k)$ is an eigenbasis of $C$, with
    $Ce_k=\varsigma_ke_k$, $\varsigma_k>0$, then
    $\sum_k\varsigma_k<\infty$, and
    \[
        \Pi_KU^{\mathrm{ball}}
        =R\frac{(\sqrt{\varsigma_1}Z_1,\ldots,
                  \sqrt{\varsigma_K}Z_K)}
                {(\sum_{j\ge1}\varsigma_jZ_j^2)^{1/2}},
    \]
    where $Z_j=\langle \zeta,e_j \rangle/\sqrt{\varsigma_j}$ are independent standard Gaussian
    random variables. In contrast to the cubic reference, the ball reference
    has bounded, but noncompact support in the norm topology of $H$.
\end{enumerate}

We end this subsection by showing that the family of finite-dimensional spherical uniform references is not coherent;
see also \cite[Section~4.1]{GonzalezSanzHallinSen2023Arxiv}. \corr{Thus, the spherical-uniform references used in finite-dimensional transport quantiles cannot yield a nondegenerate coherent reference on $H$.}

\begin{lemma}[Spherical reference measures]
\label{thm:naive-degenerate-main}
Let $U^{(K)}=R\theta^{(K)}$, where $R\sim\mathrm{Unif}(0,1)$ is
independent of a uniform direction $\theta^{(K)}$ on
$\mathbb S^{K-1}$. For every $h\in H$,
$\E\inner{\iK U^{(K)}}h^2=\norm{\Pi_Kh}^2/(3K)\to0$.
The embedded laws converge to $\delta_0$ on $H$ equipped with its
weak topology, and have no weak limit for the norm topology.
\end{lemma}

\subsection{Population maps and empirical assignments}
\label{subsec:hard-ot}

Let $F_{+,K}$ and $Q_{+,K}$ be the transport-based distribution and quantile maps between $P_K$ and $\mu_K$. \corr{They are uniquely defined almost everywhere with respect to their respective source measures.}
For distinct deterministic points \corr{$\cU_{K,n}=\{u_1,\ldots,u_n\}\subset\supp\mu_K$,} put
$\mu_{K,n}:=n^{-1}\sum_{j=1}^n\delta_{u_j}$ and define
\begin{equation}\label{eq:projected-assignment}
    \widehat\sigma\in\argmin_{\sigma\in\mathfrak S_n}
       \sum_{i=1}^n\norm{Z_i^{(K)}-u_{\sigma(i)}}^2.
\end{equation}
We write
$\widehat F_{+,K,n}^{(n)}(Z_i^{(K)})
=R_{i,K}^{\mathrm{OT}}:=u_{\widehat\sigma(i)}$ for the empirical
ranks. The empirical quantile map on the reference grid is
\begin{equation}\label{eq:projected-quantile}
    \widehat{\cQ}_{+,K}^{(n)}(u_j)
       :=\iK Z_{\widehat\sigma^{-1}(j)}^{(K)},
       \qquad 1\le j\le n.
\end{equation}
For a reference set $A\subset\R^K$, the associated empirical
quantile region is
$\{\widehat{\cQ}_{+,K}^{(n)}(u_j):u_j\in A\}$.
Its empirical content is $\#\{j:u_j\in A\}/n$.

\begin{corollary}[Fixed-dimensional distribution-freeness]
\label{thm:fixedK-df-main}
Fix $K\ge1$ and a deterministic grid of $n$ distinct points.
If $P\in\cP^\ell(H)$, then the assignment in
\eqref{eq:projected-assignment} is almost surely unique and
$\widehat\sigma$ is uniform on $\mathfrak S_n$.
Consequently, every statistic of
$(R_{1,K}^{\mathrm{OT}},\ldots,R_{n,K}^{\mathrm{OT}})$ has a
distribution determined by the reference grid alone.
\end{corollary}

\subsection{Evaluation at new observations}
\label{subsec:assignment-extension}

\corr{Dimension selection requires evaluating the empirical rank map on an independent sample. \corr{Since the assignment estimator is defined only at the observed points, we require an extension that can be evaluated at new observations. We use the cyclically monotone interpolation introduced in} \cite{Hallin2021AOS}, recalled here in the projected setting.} Fixing $z_i=Z_i^{(K)}$, choose a
Borel solution $(a,b)\in\R^n\times\R^n$ of
\begin{equation}\label{eq:assignment-dual}
    \min_{a,b}\Big\{\tfrac1n\sum_i a_i+\tfrac1n\sum_j b_j:
       a_i+b_j\ge\langle{z_i},{u_j}\rangle\text{ for all }i,j\Big\},
       \qquad b_1=0.
\end{equation}
\corr{Since \[ \norm{z_i-u_j}^2 =\norm{z_i}^2+\norm{u_j}^2-2\new{\langle z_i,u_j\rangle}, \] the assignment in \eqref{eq:projected-assignment} is equivalent to maximizing \new{$\sum_i\langle z_i,u_{\sigma(i)}\rangle$}. The problem \eqref{eq:assignment-dual} is a dual formulation of this equivalent assignment problem.}
Define the convex function
$\widehat\varphi_K(z):=\max_j\{\inner z{u_j}-b_j\}$.
Complementary slackness gives
$u_{\widehat\sigma(i)}\in\partial\widehat\varphi_K(z_i)$.
At a new point $z$, put
\begin{equation}\label{eq:assignment-extension}
    \widehat F_{K,n}^{\mathrm{ext}}(z)
       :=u_{j(z)},\qquad
    j(z):=\min\argmax_{1\le j\le n}
                   \{\inner z{u_j}-b_j\}.
\end{equation}
\corr{We use the same notation for the lifted empirical assignment and its extension to $H$. Namely, at the sample points, \[ \widehat{\bbF}_{n,K}(X_i) := \iK\widehat F_{+,K,n}^{(n)}(\Pi_KX_i), \qquad 1\le i\le n, \] while, for an arbitrary $x\in H$, 
\begin{equation}\label{eq:lifted_empirical}
\widehat{\bbF}_{n,K}(x) := \iK\widehat F_{K,n}^{\mathrm{ext}}(\Pi_Kx). 
\end{equation}
At the sample points, the extended map is understood to take the assigned values, so the two definitions agree.} The tie sets are contained in finitely many affine hyperplanes.
\corr{Thus \eqref{eq:assignment-extension} agrees with $\nabla\widehat\varphi_K$ at every differentiability point of $\widehat\varphi_K$, hence $P_K$-almost everywhere, and its values lie in the reference grid.}

\corr{We also use the lifted empirical quantile map, defined on the lifted reference grid by \[ \widehat{\bbQ}_{n,K}(\iK u_j) := \widehat{\cQ}_{+,K}^{(n)}(u_j) = \iK Z_{\widehat\sigma^{-1}(j)}^{(K)}, \qquad 1\le j\le n. \]}

\section{Consistency, rates, and choice of basis}
\label{sec:sample-level}

We first study the population and empirical approximations. The error
bounds then relate the projection dimension to the basis and the
sample size. Two-sample testing is treated as an application.

\subsection{Convergence of rank and quantile maps as dimension increases}
\label{subsec:sieve-convergence}

Let $P\in\cP^\ell(H)$ and let $\mu$ {satisfy \cref{ass:reference}}. Recall $P_K=\Pi_K\#P$, $\mu_K=\Pi_K\#\mu$, and the maps $\bbF_P$ and $\bbQ_P$ of \cref{def:ghs-rank}. For a finite-dimensional convex potential $\varphi_K$, write $\psi_K:=\varphi_K\circ\Pi_K$ for its extension to $H$. 

\begin{theorem}[Population convergence under projection]
\label{thm:sieve-convergence-main}
Let $P\in\cP^\ell(H)$ and let $\mu$ {satisfy \cref{ass:reference}}. Let $\varphi_K$ be a globally Lipschitz convex potential whose
 gradient pushes $P_K$ forward to $\mu_K$, chosen so that
 $\partial\varphi_K(\R^K)\subseteq\operatorname{cl}\operatorname{co}(\supp\mu_K)$, and put $\psi_K:=\varphi_K\circ\Pi_K$. For every $h\in H$ and every compact set $\mathcal K\subset\operatorname{int}(\operatorname{dom}\nabla\widetilde\psi)\cap\operatorname{int}(\supp P)$, where $\widetilde\psi$ is the potential of $\bbF_P$ in \cref{def:ghs-rank},
\[
    \sup_{x\in\mathcal K}\sup_{y\in\partial\psi_K(x)}
        \abs{\inner{y-\bbF_P(x)}{h}}\longrightarrow0 \quad \text{\corr{as $K\to \infty$}}.
\]
{For a product reference (\cref{prop:reference-families}), in particular the cubic reference,} the same assertion holds with $\norm{y-\bbF_P(x)}$ in place of $\abs{\inner{y-\bbF_P(x)}{h}}$. 
\end{theorem}

{For a product reference}, the subgradient ranges are contained in the compact Hilbert cube. Thus the additional compactness condition for norm convergence is satisfied. For the ball reference{, and every reference whose support is not compact}, the theorem asserts convergence in the weak topology.
\new{The statement is informative only when $\supp P$ has nonempty interior. In infinite dimension a compact set
has empty interior, so the statement says nothing when $P$ has compact support, as in \cref{ex:perturbation}.
\Cref{prop:integrated-main} has no such restriction.}

\corr{Although the preceding local convergence is only weak for references with noncompact support, the coupling argument below yields mean-square convergence of the population maps.} \corr{We use the lifted maps \[ \bbF_{P,K}:=\iK\circ F_{+,K}\circ\Pi_K, \qquad \bbQ_{P,K}:=\iK\circ Q_{+,K}\circ\Pi_K, \] which take values in $H$.}
\begin{proposition}[Mean-square convergence] \label{prop:integrated-main} 
Let $P\in\cP^\ell(H)$ and let $\mu$ satisfy \cref{ass:reference}. For $X\sim P$ and $U\sim\mu$, 
\[ \corr{\E\norm{\bbF_{P,K}(X)-\bbF_P(X)}^2\longrightarrow0,} \qquad \corr{\E\norm{\bbQ_{P,K}(U)-\bbQ_P(U)}^2\longrightarrow0} \] as $K\to\infty$. 
\end{proposition}

\subsection{Consistency of empirical ranks}
\label{subsec:weak-consistency}

For every fixed $K$, assume that the deterministic reference grids
satisfy $W_2(\mu_{K,n},\mu_K)\to0$ as $n\to\infty$.
The following result concerns the assignment ranks and the extension
used for validation. \corr{The first conclusion concerns the assignment values at the observations, whereas the second concerns $L^2(P)$-consistency of the extension used for new observations.}

\begin{theorem}[Empirical consistency] \label{thm:diagonal-main} 
Let $P\in\cP^\ell(H)$ and let $\mu$ satisfy \cref{ass:reference}. Suppose that $W_2(\mu_{K,n},\mu_K)\to0$ for every fixed $K$. Then, for every fixed $K$, \begin{equation}\label{eq:fixedK-empirical-consistency} 
\begin{split} 
&\E\left[ \frac1n\sum_{i=1}^n \norm{\widehat{\bbF}_{n,K}(X_i) -\bbF_{P,K}(X_i)}^2 \right]\longrightarrow0,\\ 
&\E\int_H \norm{\widehat{\bbF}_{n,K}(x) -\bbF_{P,K}(x)}^2\,dP(x) \longrightarrow0. 
\end{split} 
\end{equation} 
Suppose, in addition, that 
$$W_2(\iota_{K_n}\#\mu_{K_n,n},\mu)\longrightarrow 0 $$ 
along a sequence $K_n\to\infty$. Then 
\begin{equation}\label{eq:empirical-hard-consistency} 
\E\left[ \frac1n\sum_{i=1}^n \norm{\widehat{\bbF}_{n,K_n}(X_i) -\bbF_P(X_i)}^2 \right]\longrightarrow0. 
\end{equation} 
In particular, this holds for every sequence $K_n\to\infty$ when the reference grids are obtained by projecting $n$-point measures on $H$ converging to $\mu$ in $W_2$. \corr{If, in addition, the lifted reference grids are contained in a common compact subset of $H$, then \begin{equation}\label{eq:empirical-extension-joint-consistency} \E\int_H \norm{\widehat{\bbF}_{n,K_n}(x)-\bbF_P(x)}^2\,dP(x) \longrightarrow0. \end{equation} In particular, this conclusion holds for product references when the grid points belong to the corresponding Hilbert cube.}
\end{theorem}

The results in \cref{thm:diagonal-main} are qualitative. In the next subsection, we impose additional assumptions and \corr{derive quantitative bounds that \new{show how the error depends on $K$, $n$ and the reference grid}.}

\subsection{Quantitative bounds}
\label{subsec:strong-monotonicity}

Assume that the projected population map admits an extension
$F_{+,K}=\nabla\varphi_K$ to $\R^K$, with $\varphi_K$ differentiable
and convex, and constants $0<\lambda_K\le L_K<\infty$ such that
\begin{equation}\label{eq:projected-strong-monotonicity}
\begin{aligned}
 \inner{F_{+,K}(x)-F_{+,K}(x')}{x-x'}&\ge\lambda_K\norm{x-x'}^2,\\
 \norm{F_{+,K}(x)-F_{+,K}(x')}&\le L_K\norm{x-x'},
 \qquad x,x'\in\R^K.
\end{aligned}
\end{equation}
Thus $\varphi_K$ is $\lambda_K$-strongly convex and has an
$L_K$-Lipschitz gradient.  The bound below is a specialization
of the stability inequality of \cite[Corollary~3]{BalakrishnanManole2026}.
\corr{We observe that, under \eqref{eq:projected-strong-monotonicity}, $F_{+,K}$ is invertible, and its inverse is the population quantile map $Q_{+,K}$. In particular, $Q_{+,K}$ is $1/\lambda_K$-Lipschitz and $1/L_K$-strongly monotone.}

\begin{theorem}\label{thm:quantitative-sieve-main}\corr{
Suppose that \eqref{eq:projected-strong-monotonicity} holds, and put $P_{K,n}:=\frac1n\sum_{i=1}^n\delta_{\Pi_KX_i}$, $a_{K,n}:=W_2(P_{K,n},P_K)$ and $b_{K,n}:=W_2(\mu_{K,n},\mu_K)$\new{. Then}, almost surely, \begin{equation}\label{eq:quantitative-sieve-empirical} 
\begin{split} 
\frac1n\sum_{i=1}^n \norm{\widehat{\bbF}_{n,K}(X_i) -\bbF_{P,K}(X_i)}^2 \le{}& L_K^2a_{K,n}^2 +\frac{L_K}{\lambda_K}b_{K,n}^2 +2L_Ka_{K,n}b_{K,n}. 
\end{split} 
\end{equation} 
Moreover, 
\begin{equation}\label{eq:quantitative-sieve-quantile} 
\begin{split} \frac1n\sum_{j=1}^n \norm{\widehat{\bbQ}_{n,K}(\iK u_j) -\bbQ_{P,K}(\iK u_j)}^2 \le{}& \frac{b_{K,n}^2}{\lambda_K^2} +\frac{L_K}{\lambda_K}a_{K,n}^2 +\frac{2}{\lambda_K}a_{K,n}b_{K,n}. 
\end{split} 
\end{equation}} 
\end{theorem}

\corr{In the last result $a_{K,n}$ is the empirical approximation error of the projected data distribution, whereas $b_{K,n}$ is the approximation error of the reference grid.  \Cref{thm:quantitative-sieve-main} controls the estimation error of the lifted empirical maps. To compare the empirical rank map directly with its Hilbertian population target, set, for $X\sim P$, \[ A_K:=\E\norm{\bbF_{P,K}(X)-\bbF_P(X)}^2. \] This is the population projection error, which, under the assumptions of \cref{prop:integrated-main}, satisfies $A_K\to 0$ as $K\to\infty$.}

\begin{corollary} \label{cor:quantitative-sieve-hilbert} 
Under the assumptions of \cref{thm:quantitative-sieve-main}, 
\begin{equation}\label{eq:quantitative-sieve-hilbert} 
\E\Big[ \frac 1 n\sum_{i=1}^n \|{\widehat{\bbF}_{n,K}(X_i)-\bbF_P(X_i)}\|^2 \Big] 
\leq 2A_K+2(L_K^2+L_K)\E a_{K,n}^2 +2\Big(\frac{L_K}{\lambda_K}+L_K\Big)b_{K,n}^2. 
\end{equation} 
\end{corollary}

The three terms in \eqref{eq:quantitative-sieve-hilbert} describe
projection, sampling, and reference-grid errors.
For fixed $K$ and bounded $P_K$, \cite{FournierGuillin2015} gives 
\[ \E a_{K,n}^2\le C_K r_{n,K}, \qquad r_{n,K}:= \begin{cases} n^{-1/2},&K<4,\\ n^{-1/2}\log(1+n),&K=4,\\ n^{-2/K},&K>4. \end{cases} \] 
If the equal-weight reference grid also satisfies
$b_{K,n}^2\le C_Kn^{-2/K}$, the projected squared rank error
is $O_K(r_{n,K}+n^{-2/K})$. \new{The projection error $A_K$ decreases with $K$, while these rates deteriorate with
$K$; this is the trade-off in the choice of $K$ at a fixed sample size. The constants $C_K$ are not explicit,
however, and under the geometric decay of \cref{cor:geometric-rates} the sampling and grid terms can be bounded
uniformly in $K$.} Next we bound the projection error, which depends on the adequacy of the chosen basis.  For simplicity, we sample $U_1,\ldots,U_n$ iid with law $\mu$,
independent of $X_1,\ldots,X_n$, and construct
the reference grid by projecting these observations, i.e.,
$\mu_{K,n}:=\frac1n\sum_{j=1}^n
    \delta_{\Pi_KU_j}.$

\begin{corollary} \label{cor:geometric-rates} \corr{
Suppose that $P$ and $\mu$ have supports contained in balls of radii $B$ and $M$, respectively, and that \eqref{eq:projected-strong-monotonicity} holds with $L:=\sup_K L_K<\infty$ and $\lambda:=\inf_K\lambda_K>0$. Assume that, for some $C_P,C_\mu,a_P,a_\mu>0$, 
\begin{equation}\label{eq:geometric-coordinate-tails} 
\E\norm{X-\iK\Pi_KX}^2\le C_Pe^{-a_PK}, \qquad \E\norm{U-\iK\Pi_KU}^2\le C_\mu e^{-a_\mu K}.
\end{equation} 
Then the population projection error satisfies $A_K\le\frac{LC_\mu}{\lambda}e^{-a_\mu K}$. As a consequence, if we put 
$$c_*:=\min\{a_P,a_\mu,1\}, \qquad D_P:=6C_P+\new{c_0}B^2, \quad \text{and} \quad D_\mu:=6C_\mu+\new{c_0}M^2,$$
\new{where $c_0$ is an absolute constant ($c_0=120e^{10}$ suffices),} then, for every $K\geq 1$ and $n\geq 2$,
\begin{equation}\label{eq:geometric-total-risk} 
\begin{aligned} 
&\E\left[ \frac1n\sum_{i=1}^n \norm{\widehat{\bbF}_{n,K}(X_i)-\bbF_P(X_i)}^2 \right]\\ 
&\qquad\le \frac{2LC_\mu}{\lambda}e^{-a_\mu K} +\left[ 2(L^2+L)D_P +2\left(\frac L\lambda+L\right)D_\mu \right]e^{-c_*\sqrt{\log n}}, 
\end{aligned} 
\end{equation} 
where the expectation is over both the data and reference samples. In particular, \new{for every $K_n\ge\left\lceil\sqrt{\log n}\right\rceil$} we obtain
$$\E\left[ \frac1n\sum_{i=1}^n \norm{\widehat{\bbF}_{n,K_n}(X_i)-\bbF_P(X_i)}^2 \right] \le C_*e^{-c_*\sqrt{\log n}},$$ where \[ C_*= \frac{2LC_\mu}{\lambda} +2(L^2+L)D_P +2\left(\frac L\lambda+L\right)D_\mu. \]} 
\end{corollary}

\corr{For a centered distribution, geometric decay of the covariance eigenvalues implies the corresponding bound in \eqref{eq:geometric-coordinate-tails} when the projection basis is an eigenbasis of its covariance operator. To apply \cref{cor:geometric-rates}, however, the coordinate-tail bounds for both $P$ and $\mu$ must hold in the same projection basis. The following example verifies these bounds directly and also shows that the assumptions of the corollary are compatible with nonlinear, non-Gaussian transport maps. In this example the population rank map is explicitly known, making the bound directly verifiable in simulation.}

\begin{example}[A monotone perturbation of the reference] \label{ex:perturbation} 
Let $\mu$ be the product reference of \cref{prop:reference-families} with \[ \xi_k=\lambda_kV_k, \qquad \lambda_k=\rho^{k-1}, \qquad 0<\rho<1, \] where the $V_k$ are independent and uniform on $[-1/2,1/2]$. Fix $0\le\varepsilon<1$ and define 
$h(s)=s^2-\frac 1 4$, $|s|\le\frac 1 2$, extending $h$ linearly to $\R$ with derivative $-1$ on $(-\infty,-1/2)$ and derivative $1$ on $(1/2,\infty)$. Put \[ t_k(x):=x+\varepsilon\lambda_k h(x/\lambda_k), \qquad X:=\sum_{k\ge1}t_k(\xi_k)e_k, \] and let $P$ be the law of $X$. Each $t_k$ is strictly increasing, with $1-\varepsilon\le t_k'\le1+\varepsilon$, and maps $[-\lambda_k/2,\lambda_k/2]$ onto itself. Consequently, the coordinates of $X$ are independent and have densities on these intervals; \corr{for $\varepsilon>0$, these densities are non-symmetric.} Let 
$$T_K(x_1,\ldots,x_K) := (t_1(x_1),\ldots,t_K(x_K)).$$ 
Then $P_K=(T_K)_\#\mu_K$, and $T_K$ is the gradient of a convex function. 
Consequently, $Q_{+,K}=T_K$, $F_{+,K}=T_K^{-1}$. Moreover, the Hilbertian distribution map satisfies 
$$\bbF_P(X)=U, \qquad U:=\sum_{k\ge1}\xi_ke_k,$$ and the lifted projected map satisfies 
\corr{$\bbF_{P,K}(X) =\iK F_{+,K}(\Pi_KX) =\iK\Pi_KU$.} 
The condition \eqref{eq:projected-strong-monotonicity} holds for every $K$ with $\lambda_K=\frac1{1+\varepsilon}$, $L_K=\frac1{1-\varepsilon}$. Both $P$ and $\mu$ have support contained in the ball of radius $\{4(1-\rho^2)\}^{-1/2}$, and $P\in\cP^\ell(H)$. Furthermore, \eqref{eq:geometric-coordinate-tails} holds with $a_P=a_\mu=2\log(1/\rho)$, $C_\mu=\frac1{12(1-\rho^2)}$ and $C_P=\frac1{4(1-\rho^2)}$. Finally, 
\corr{$$ A_K =\E\norm{\bbF_{P,K}(X)-\bbF_P(X)}^2=\E\norm{\iK\Pi_KU-U}^2 =\frac{\rho^{2K}}{12(1-\rho^2)}.$$} 
Thus \cref{cor:geometric-rates} applies. In particular, $K_n=\lceil\sqrt{\log n}\rceil$ gives the bound $e^{-c_*\sqrt{\log n}}$, where $c_*=\min\{2\log(1/\rho),1\}$. 
\end{example}
The verification is in \cref{subsec:app-population-proofs}. 
\corr{The simulation in \cref{subsec:app-example} examines the empirical squared rank error appearing on the left-hand side of \eqref{eq:geometric-total-risk}. At $K_n=\nGeoKn$, this error decreases from $\nGeoErrKnSmall$ for $n=64$ to $\nGeoErrKnLarge$ for $n=2048$. At $n=2048$, minimizing the validation criterion selects an average dimension $\nGeoKminLarge$ and gives error $\nGeoErrKminLarge$, close to the best fixed candidate dimension ($K=\nGeoKbestLarge$, error $\nGeoErrBestLarge$).} The next subsection deals with the estimation of a data-driven  basis, and \cref{subsec:tuning} gives an empirical rule for the selection of $K$.

\subsection{Estimated bases on an independent sample}
\label{subsec:estimated-basis}

The results of Sections 3 and 4.1–4.3 assume that the projection basis is fixed. We now show that the same conclusions continue to hold when the basis is estimated from an independent sample via functional principal component analysis (FPCA). Suppose the basis is estimated by FPCA from a sample $\cI_0$ of $n_0$ iid observations with law $P$, independent of the samples used to fit and calibrate the ranks. Conditionally on $\cI_0$, the empirical basis is fixed, so exact distribution-freeness continues to hold for every fixed $K$ whenever the projected law satisfies the regularity condition. The effect on the population maps is determined by the discrepancy between the projected distributions.

Let $\Gamma$ be the covariance operator of $P$, with eigenvalues $\vartheta_1\ge\vartheta_2\ge\cdots$ and orthonormal eigenfunctions $(e_k)_{k\ge1}$. Since $P\in\cP^\ell(H)$ assigns zero mass to affine hyperplanes, $\Gamma$ is injective. Denote by $\widehat\Gamma$ the empirical covariance operator from $\cI_0$, with eigenfunctions $(\widehat e_k)$ completed measurably to an orthonormal basis. Let $\widehat\Pi_K$ and $\widehat\iota_K$ be the associated projection and embedding, and put $\widehat P_K:=\widehat\Pi_K\#P$, conditionally on $\cI_0$. 
\corr{The reference is defined in this basis using the same coefficient specification as in \cref{sec:ghs-adapt}; for the centered cubic and ball references, this means the same sequences $(\lambda_k)$ and $(\varsigma_k)$.} Additionally, we set $\vartheta_0=\infty$ and $\mathrm{sep}_k:=\min(\vartheta_{k-1}-\vartheta_k,\vartheta_k-\vartheta_{k+1})$.

\begin{proposition}[Estimated FPCA basis]
\label{prop:estimated-basis-main}
Let $P\in\cP^\ell(H)$ have simple covariance eigenvalues $\vartheta_1>\vartheta_2>\cdots$, and let $\mu$ \corr{satisfy \cref{ass:reference,ass:sign-invariance}}. Suppose that
$\cI_0$, of size $n_0$, is independent of the samples
used to fit and calibrate the ranks. Set $\operatorname{sign}(0)=1$ and write
$\eta_k:=\operatorname{sign}\inner{\widehat e_k}{e_k}$,
$J:=\operatorname{diag}(\eta_1,\ldots,\eta_K)$, and
$\Sigma:=\E[X\otimes X]$.
\begin{enumerate}[label=(\roman*)]
\item The reference constructed in the estimated basis
has coefficient law $\mu_K$, so the reference grids and
calibrations are unchanged.

\item Conditionally on $\cI_0$, the fixed-dimensional
distribution-free properties of \cref{thm:fixedK-df-main}
hold for the estimated coordinates whenever their
hypotheses hold. They also hold unconditionally.

\item Conditionally on $\cI_0$,
\[
    W_2^2(J\#\widehat P_K,P_K)
    \le\|{\Sigma}\|_{\mathrm{op}}
    \sum_{k=1}^K\min\bigg\{2,
    \frac{8\|{\widehat\Gamma-\Gamma}\|_{\mathrm{op}}^2}
    {\mathrm{sep}_k^2}\bigg\}.
\]
If $\E\| X\|^4<\infty$, the right-hand side is
$O_P(n_0^{-1})$ for fixed $K$.

\item \corr{There exists a deterministic sequence $K(n_0)\to\infty$ such that}
\[
\begin{aligned}
&\E\Bigl[
\|{\widehat\iota_{K(n_0)}
\widehat F_{+,K(n_0)}(\widehat\Pi_{K(n_0)}X)
-\bbF_P(X)}\|^2
\Bigm|\cI_0\Bigr]
\longrightarrow 0
\end{aligned}
\]
in probability as $n_0\to\infty$.
\end{enumerate}
\end{proposition}

\corr{A few comments are in order now. The simplicity assumption is only used to identify individual eigenfunctions; subspace versions of the argument could be developed under eigenvalue multiplicities. Assertion (iv) shows that estimation of the projection basis does not destroy consistency, provided that the dimension sequence grows sufficiently slowly relative to the basis sample size.} The rate in (iii) concerns the projected data law; the convergence of
the map in (iv) is qualitative. The factor
$\sum_{k\le K}\mathrm{sep}_k^{-2}$ shows the cost of estimating higher
components. Small eigenvalue gaps increase the basis error. 
\corr{This illustrates a further benefit of projection-based dimension reduction: estimating higher-order components may introduce substantial additional variability.}

\subsection{An application to two-sample testing}
\label{sec:rank-tests}

The projected ranks also give tests of $H_0:P=Q$. This application
follows the rank-energy construction in
\cite{DebSen2023JASA,GonzalezSanzHallinSen2023Arxiv}.
For laws $A,B$ with finite first moments on a Hilbert space, write
\begin{equation}\label{eq:energy-distance}
 \ED(A,B):=2\E\norm{Y-Z}-\E\norm{Y-Y'}-\E\norm{Z-Z'},
\end{equation}
where $Y,Y'$ have law $A$, $Z,Z'$ have law $B$, and all four variables
are independent. This distance is nonnegative and vanishes exactly
when $A=B$ \cite{SzekelyRizzo2013,Lyons2013}.

Let $X_1,\ldots,X_{n_1}$ and $X_{n_1+1},\ldots,X_N$ be independent
samples from $P$ and $Q$, with $N=n_1+n_2$. Compute the pooled
assignment ranks $R_i=R_{i,K}^{\mathrm{OT}}$ against an $N$-point
reference grid, and put
\begin{equation}\label{eq:rank-energy-sieve}
 \mathsf E_N:=\frac{2}{n_1n_2}\sum_{i\le n_1<j}\norm{R_i-R_j}
 -\frac1{n_1^2}\sum_{i,i'\le n_1}\norm{R_i-R_{i'}}
 -\frac1{n_2^2}\sum_{j,j'>n_1}\norm{R_j-R_{j'}}.
\end{equation}
Let $c_{N,\alpha}$ be the $(1-\alpha)$-quantile of the statistic
computed from a uniform permutation of the reference grid.
The test rejects when $\mathsf E_N>c_{N,\alpha}$.

\begin{proposition}[Finite-sample validity]
\label{prop:rt-df-main}
Under $H_0$, suppose that $P\in\cP^\ell(H)$, the coefficient grid is
deterministic with distinct points, and the assignment is almost
surely unique. The basis and any centering may be fixed or computed
from the pooled observations by a Borel rule invariant under their
permutations{; so may the dimension $K$, also with randomization independent of the observations, for
instance by the rule of \cref{subsec:tuning} applied to a random split of the pooled sample}. Then the pooled ranks are uniform over the permutations
of the grid. The test has level at most $\alpha$, and size $\alpha$
with randomization at the critical value.
\end{proposition}

For pooled FPCA, we use a simple leading spectrum and fix each sign
by making its largest absolute coefficient in a fixed basis positive,
with ties resolved by the smallest index. Uniqueness of the assignment
in the estimated coordinates is a separate assumption. \new{A permutation test based on any statistic of the
curves, such as the energy distance between them, is also exact under $H_0$. What the rank test adds is a null
distribution that depends only on the reference grid, the sample sizes and $K$, so its critical values can be
computed once and reused, and a split of the evidence into radial ranks and signs that share this null
(\cref{subsec:real-gait}).} The next
result uses a deterministic complete basis.

Suppose $n_1/N\to\theta\in(0,1)$ and set
$\Lambda:=\theta P+(1-\theta)Q$.
For its projected rank map $F_{+,K}^\Lambda$, define
$\mathcal E_K:=\ED((F_{+,K}^\Lambda)_\#P_K,(F_{+,K}^\Lambda)_\#Q_K)$
and
$\mathcal E_\infty:=\ED((\bbF_\Lambda)_\#P,(\bbF_\Lambda)_\#Q)$.

\begin{theorem}[Consistency with coherent references]
\label{thm:rt-coherent}
Let $P,Q\in\cP^\ell(H)$, let $\mu$ {satisfy \cref{ass:reference}},
and use a deterministic complete orthonormal basis.
For fixed $K$, if $W_2(\mu_{K,N},\mu_K)\to0$, then
$\mathsf E_N\to\mathcal E_K$ in probability, and
$\mathcal E_K>0$ exactly when $P_K\ne Q_K$.
Moreover, $\mathcal E_K\to\mathcal E_\infty$ as $K\to\infty$,
and $\mathcal E_\infty>0$ for $P\ne Q$. Suppose, in addition, that $K_N\to\infty$ and that the grids are
projections of deterministic points $v_{1,N},\ldots,v_{N,N}\in\supp\mu$
with distinct projections and
$W_2(N^{-1}\sum_j\delta_{v_{j,N}},\mu)\to0$ in $H$.
Then
\begin{equation}\label{eq:rt-joint-coherent}
    \mathsf E_N\longrightarrow\mathcal E_\infty
    \quad\text{in probability},\qquad
    \Pp_{P,Q}(\mathsf E_N>c_{N,\alpha})\longrightarrow1
    \quad\text{for }P\ne Q.
\end{equation}
\end{theorem}

\corr{Consistency relies on the coherent-reference construction developed in Section 3, which allows the projected rank functions to approximate a single population rank map on $H$. Without coherence, the finite-dimensional rank maps would generally correspond to different transport problems and need not admit a common infinite-dimensional limit.}
\cref{thm:rt-coherent} includes every reference satisfying \cref{ass:reference} and every sequence $K_N\to\infty$
under the Hilbert-space grid approximation. Pooled FPCA is covered
by \cref{prop:rt-df-main} for finite-sample validity. Its use in the
numerical tests is kept separate from the fixed-basis consistency
statement.

\section{Empirical selection of the projection dimension}
\label{subsec:tuning}

The bounds in \cref{subsec:strong-monotonicity}
\new{depend on constants of the unknown population maps}. We now give a data-driven selection criterion.

\subsection{A common space for the candidate maps}
\label{subsec:tuning-dimension}

Fix the number $T$ of available coefficients, and let
$\mathcal K_n\subset\{1,\ldots,T\}$ be a finite set of candidate
dimensions. Fit \eqref{eq:assignment-extension} on a training sample
of size $n$. For $z\in\R^T$ and $K\in\mathcal K_n$, put
\begin{equation}\label{eq:selection-embedded-map}
    \widehat G_K(z):=
       \bigl(\widehat F_{K,n}^{\mathrm{ext}}(z_1,\ldots,z_K),
                  0,\ldots,0\bigr).
\end{equation}
This is the gradient, almost everywhere under $P_T$, of the convex
function $z\mapsto\widehat\varphi_K(z_1,\ldots,z_K)$.
All candidate maps take values in a ball of radius
$R:=\sup_{u\in\supp\mu}\norm u$ and are compared with the same
reference $\mu_T$.   The basis is fixed before the validation sample is observed. It may
be estimated on a separate sample as in
\cref{prop:estimated-basis-main}, in which case the statements in
this section are conditional on that sample. For finite $T$, the
target in those coordinates is the \corr{finite-dimensional population transport} map from $P_T$ to
$\mu_T$.

\subsection{Validation criterion}
\label{subsec:tuning-pushforward}

Let $Z_1',\ldots,Z_{n_v}'$ be independent observations from $P_T$,
and let $U_1',\ldots,U_{m_v}'$ be independent draws from $\mu_T$,
all independent of the training sample. Conditional on the training
sample, define
$D(K):=\ED(\widehat G_K\#P_T,\mu_T)$ using
\eqref{eq:energy-distance}.
With $a_i^K:=\widehat G_K(Z_i')$ and $b_j:=U_j'$, put
\begin{equation}\label{eq:tuning-pushforward-empirical}
\begin{split}
 \widehat D(K):={}&\frac{2}{n_vm_v}\sum_{i,j}\norm{a_i^K-b_j}
 -\frac1{n_v^2}\sum_{i,i'}\norm{a_i^K-a_{i'}^K}
 -\frac1{m_v^2}\sum_{j,j'}\norm{b_j-b_{j'}}.
\end{split}
\end{equation}
Use the same validation data and reference draws for every $K$.
The basic rule minimizes \eqref{eq:tuning-pushforward-empirical}.
We also consider the smallest $\widehat K$ such that
\begin{equation}\label{eq:tuning-parsimony}
    \widehat D(\widehat K)
       \le\min_{K\in\mathcal K_n}\widehat D(K)+s_n,
       \qquad s_n\ge0.
\end{equation}
We have the following consistency result. \corr{It shows that the selected dimension is asymptotically as good as the best candidate according to the validation criterion.}
\begin{theorem}[Selection of the projection dimension] \label{thm:dimension-selection} 
Let $\mathcal K_n\subset\{1,\ldots,T\}$ be a finite set of candidate dimensions. Suppose that the reference $\mu_T$ has support contained in a ball of radius $R$. Conditionally on the training sample, let $h:=n_v^{-1}+m_v^{-1}$. 
For every $\gamma\in(0,1)$, with probability at least $1-\gamma$, 
\begin{equation}\label{eq:validation-uniform-bound} 
\sup_{K\in\mathcal K_n} \bigl|\widehat D(K)-D(K)\bigr| \le 2Rh +R\sqrt{32h\log\!\left({2|\mathcal K_n|}/{\gamma}\right)}.
\end{equation} 
Consequently, the selected dimension in \eqref{eq:tuning-parsimony}%
satisfies 
\begin{equation} \label{eq:validation-oracle-bound}
D(\widehat K) \le \min_{K\in\mathcal K_n}D(K) +s_n +4Rh +2R\sqrt{32h\log\!\left({2|\mathcal K_n|}/{\gamma}\right)}. 
\end{equation} 
In particular, if $n_v,m_v\to\infty$, $\log|\mathcal K_n| =o\!\left(\min\{n_v,m_v\}\right)$ and $s_n\to 0$ {in probability}, then 
\[ D(\widehat K) -\min_{K\in\mathcal K_n}D(K) \longrightarrow0 \qquad\text{in probability}.\] 
Suppose, in addition, that there exists a possibly random sequence $\widetilde K_n\in\mathcal K_n$, measurable with respect to the training sample, such that $\int_{\mathbb R^T} \bigl\| \widehat G_{\widetilde K_n}(z)-F_{+,T}(z) \bigr\|^2\,dP_T(z) \longrightarrow 0$ in probability. Then the selected map is also consistent: 
\begin{equation} \label{eq:selected-map-consistency}
\int_{\mathbb R^T} \bigl\| \widehat G_{\widehat K}(z)-F_{+,T}(z) \bigr\|^2\,dP_T(z) \longrightarrow0 \qquad\text{in probability}. 
\end{equation} 
\end{theorem}

\section{Numerical results}
\label{sec:illustration}

We examine the selection of $K$, the choice of basis, and the
inverse-assignment quantiles. We then report two-sample tests based
on the same projection method. Additional results and implementation
details are in \cref{sec:app-simulation}.

\subsection{Selection of the projection dimension}

We use $T=8$ coefficients and the centered cubic reference with widths
$\lambda_k=k^{-1}$. The data are generated as $X=Q(U)$, $U\sim\mu_T$.
The first model is $Q(u)=2u$. In the second model,
\begin{equation}\label{eq:simulation-block-model}
    Q(u)=2u+4\norm{u_{1:3}}^2(u_1,u_2,u_3,0,\ldots,0).
\end{equation}
The latter is the gradient of
$u\mapsto\norm u^2+\norm{u_{1:3}}^4$.
Thus the population quantile maps are known, and the population ranks
of the simulated observations are the generating values of $U$.

For each model, we use training samples of size $64$ and $128$.
The candidate dimensions are $K\in\{1,2,4,8\}$, and each reference
grid has the same size as the training sample. The candidates use
projections of one reference sample. The criterion in
\eqref{eq:tuning-pushforward-empirical} uses $256$ validation
observations and $256$ independent reference draws.
We compare its minimizer with the smallest dimension allowed by
\eqref{eq:tuning-parsimony}. The tolerance is the empirical
$90\%$-quantile from $100$ independent pairs of reference samples.
The selected maps are evaluated on $2048$ new observations.
Each configuration is repeated $100$ times.

We consider the ordered population basis and an FPCA basis estimated
from $256$ independent observations. The reference is constructed
in the chosen basis. The reported error is relative to the
population-basis rank map, so the FPCA errors include the effect of
estimating the reference orientation. We report the mean of
$\sum_i\norm{\widehat F(X_i)-U_i}^2/\sum_i\norm{U_i}^2$ on the test
sample. The smallest test error among the four candidates is also
reported; it is used only for comparison.

\begin{table}[t]
\centering\small
\setlength{\tabcolsep}{4pt}
\caption{Selection of $K$ by validation. Mean selected dimensions and
relative squared rank errors over $100$ replications. ``Min.'' minimizes
the criterion; ``tol.'' uses the reference-based tolerance; ``best'' is
the smallest test error among the four candidates.}
\label{tab:selection-K}
\begin{tabular}{llrccccc}
\toprule
Model & Basis & $n$ & $K_{\rm min}$ & $K_{\rm tol}$ & Min. & Tol. & Best\\
\midrule
Affine & Fixed & 64 & 6.06 & 2.78 & 0.273 & 0.262 & 0.254\\
Affine & FPCA & 64 & 6.08 & 2.72 & 0.269 & 0.258 & 0.250\\
Affine & Fixed & 128 & 6.56 & 2.78 & 0.208 & 0.213 & 0.190\\
Affine & FPCA & 128 & 6.42 & 2.78 & 0.210 & 0.213 & 0.192\\
\addlinespace
Block & Fixed & 64 & 5.72 & 2.76 & 0.271 & 0.262 & 0.254\\
Block & FPCA & 64 & 5.72 & 2.66 & 0.273 & 0.262 & 0.255\\
Block & Fixed & 128 & 6.60 & 2.92 & 0.213 & 0.211 & 0.193\\
Block & FPCA & 128 & 6.16 & 2.90 & 0.216 & 0.218 & 0.200\\
\bottomrule
\end{tabular}
\end{table}

\Cref{tab:selection-K} shows that the tolerance selects smaller
dimensions. At $n=64$, it also gives smaller mean errors than direct
minimization in both models and both bases. At $n=128$, direct
minimization gives smaller errors in three of the four configurations.
The best candidate generally uses about four coordinates, whereas
the direct criterion selects about six and the tolerance selects
about three. These results show the difference between fitting the
reference distribution and minimizing squared rank error.

The FPCA results are close to those for the ordered population basis
in these models. To examine the effect of ordering, we also reverse
the fixed basis while keeping the same reference measure on the
original space. Both rules then select $K=8$ in every replication.
At $K=1$, the relative rank error is about $0.99$, compared with
about $0.37$--$0.39$ in the ordered basis.
The full comparison is in \cref{tab:basis-comparison}.
Thus the small-dimensional approximation depends on which directions
are retained, as indicated by \cref{cor:geometric-rates}.

\begin{table}[t]
\centering\small
\caption{Relative squared error of inverse-assignment quantiles in the
ordered basis. }
\label{tab:quantile-errors}
\begin{tabular}{lrcccc}
\toprule
Model & $n$ & $K=1$ & $K=2$ & $K=4$ & $K=8$\\
\midrule
Affine & 64 & 0.389 & 0.273 & 0.263 & 0.305\\
Affine & 128 & 0.367 & 0.229 & 0.193 & 0.226\\
Block & 64 & 0.343 & 0.240 & 0.241 & 0.272\\
Block & 128 & 0.314 & 0.189 & 0.171 & 0.197\\
\bottomrule
\end{tabular}
\end{table}
\Cref{tab:quantile-errors} reports errors of the inverse assignments
in the fixed ordered basis. For the affine model at $n=128$, the mean
relative error is $0.367$ at $K=1$, $0.193$ at $K=4$, and $0.226$ at
$K=8$. For the block model the respective values are $0.314$,
$0.171$, and $0.197$. The added coordinates reduce projection error
but increase assignment error at these sample sizes.

\subsection{Two-sample tests}

The additional test experiments in \cref{tab:rank-tests-K64} use
$64$ Fourier coefficients observed at $128$ points, balanced samples
of size $100$ per group, $400$ replications, and $499$ permutations.
The ball-reference grid is projected from $256$ Gaussian coordinates,
and the basis is estimated by pooled FPCA with a permutation-invariant
sign rule. The table also includes coefficient and curve energy tests
and spherical-reference comparisons.

For the reflected skewed distribution with coefficient scales
$k^{-1}$, the ball-reference rejection frequencies lie between
$0.56$ and $0.60$ for $K\ge4$. With scales $k^{-1/2}$, its rejection
frequency at $K=64$ is $0.56$, compared with $0.37$ for the coefficient
energy test. For a shift in the eighth coefficient with scales
$k^{-1}$, the ball-reference frequency is at most $0.19$ over the
reported dimensions. The results therefore depend on the location
of the difference between the two distributions. These finite-sample
comparisons complement the validity and consistency statements in
\cref{sec:rank-tests}.

\section{Real data}
\label{sec:real-data}

\subsection{Healthy heartbeats and the choice of \texorpdfstring{$K$}{K}}
\label{subsec:real-ecg}

PTB-XL \cite{WagnerEtAl2020PTBXL,WagnerEtAl2022PTBXLdata,GoldbergerEtAl2000PhysioNet} is a public collection of
ten-second clinical electrocardiograms with diagnostic labels. For each record \new{labeled} healthy we compute the
median beat of lead II from the raw recording, in mV, from $0.5$\,s before to $0.7$\,s after the R peak, at 600
points (\cref{subsec:app-real-data}). One record per patient gives $\nEcgPatients$ beats. The patients are split at
random. We select $\nEcgBasis$ to estimate the FPCA basis, $\nEcgTrain$ for the assignment and $\nEcgVal$ for validation.
We use the ball reference with $\varsigma_k=k^{-2}$ in the estimated basis, $T=\nEcgT$ coefficients, and the
tolerance rule \eqref{eq:tuning-parsimony} with $14$ candidates up to $K=T$ (\cref{subsec:app-real-data}).

\begin{figure}[t]
\centering
\includegraphics[width=\textwidth]{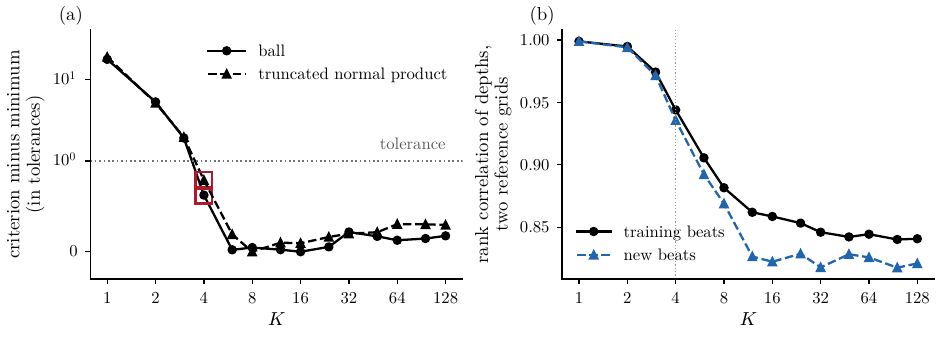}
\caption{Heartbeats. (a) Validation criterion minus its minimum, in units of the tolerance, for the ball
reference (solid) and the product reference with truncated normal coordinates (dashed); squares mark the selected
$K$. (b) Rank correlation between the depths obtained with two independent reference grids, for the training beats
and for new beats ranked through the extension \eqref{eq:assignment-extension}; the dotted line marks the selected
$K$.}
\label{fig:ecg-k}
\end{figure}

The criterion decreases steeply up to $K=4$ and is flat afterwards (\cref{fig:ecg-k}a). The rule selects
$K=\nEcgK$; these components explain $\nEcgVarK\%$ of the variance. The minimum is attained at $K=\nEcgKmin$, and
the full-dimensional assignment, $K=T$, which applies the Hilbertian construction directly to all recorded
coefficients, is within $\nEcgFullTol$ tolerances of the minimum. \corr{The additional coordinates provide little improvement in the fit to the reference, but they noticeably change the ranks.} 
When the same beats are assigned to two independent
reference grids, the rank correlation between their two depths decreases from $\nEcgStabK$ at $K=\nEcgK$ to
$\nEcgStabFull$ at $K=T$; for new beats, ranked through the extension \eqref{eq:assignment-extension}, it
decreases from $\nEcgStabOosK$ to $\nEcgStabOosFull$ (\cref{fig:ecg-k}b). Beyond the selected dimension, the
ordering of the beats depends increasingly on the reference grid rather than on the data. \new{At the minimizer
$K=\nEcgKmin$ the correlation is already $\nEcgStabKmin$. This is why we use the tolerance rule on real data: it
gives up a slightly better fit to the reference for an ordering that does not depend on the grid. The rule is
conservative. In \cref{ex:perturbation}, whose late coordinates are small, it selects on average $K=\nGeoKtolLarge$,
with rank error $\nGeoErrKtolLarge$ against $\nGeoErrKminLarge$ for the minimizer at $n=2048$
(\cref{subsec:app-example}).} A product reference
with truncated normal coordinates (\cref{prop:reference-families}) also selects $K=\nEcgKThird$, with depths
rank-correlated $\nEcgDepthCorThird$ with those of the ball reference.

\subsection{Healthy and pathological gait}
\label{subsec:real-gait}

GaitRec \cite{HorsakEtAl2020} contains ground reaction forces of patients with musculoskeletal impairments and of
healthy controls. We use the vertical force of the right foot over the stance phase, normalized to body weight and
recorded at 101 points, one trial per subject: $\nGaitHC$ healthy controls, and $\nGaitA$, $\nGaitK$, $\nGaitH$
and $\nGaitC$ patients with impairments of the ankle, knee, hip and calcaneus. For each pathology we compare the
healthy and pathological laws with the rank test of \cref{sec:rank-tests}: pooled FPCA with $T=64$, the dimension
selected as in \cref{subsec:real-ecg} on a random split of the pooled sample, so that \cref{prop:rt-df-main}
applies, the ball reference, and $\nGaitPerm$ permutations. Every function of the pooled ranks gives an exact test
with the same permutations, so we split the rank test into a test on the radial ranks, which uses only the depth,
and a test on the signs. For comparison, the rank-sum test of the modified band depths \cite{LopezPintadoRomo2009} in the pooled
sample, a depth-based rank test in the spirit of \cite{LiuSingh1993}, also uses depth only.

\begin{figure}[t]
\centering
\includegraphics[width=\textwidth]{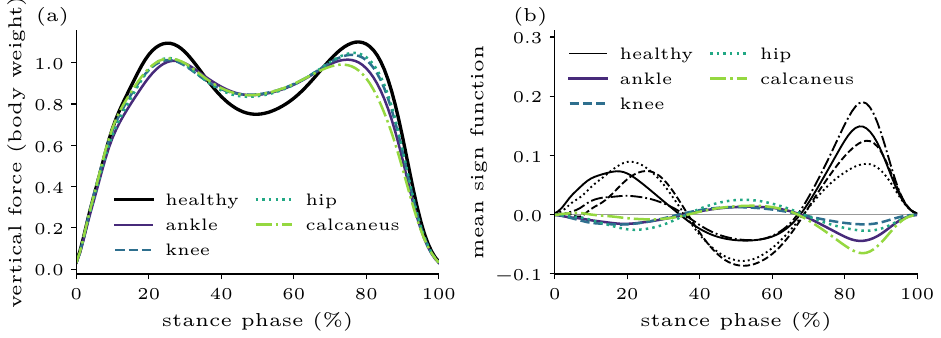}
\caption{Gait. (a) Mean vertical ground reaction force of each group over the stance phase. (b) Mean sign function
of each pathological group \new{and of the healthy controls in the same comparison (black, same line style)}.}
\label{fig:gait}
\end{figure}

\begin{table}[t]
\centering\small
\caption{GaitRec: $p$-values of exact permutation tests of equality of the healthy ($n_1=\nGaitHC$) and
pathological ($n_2$) laws, with $\nGaitPerm$ permutations. $\widehat K$: selected dimension. Ranks: rank test of
\cref{sec:rank-tests}; Radial and Signs: its parts based on the radial ranks (depth) and on the signs; MBD: rank-sum
test of the modified band depths.}
\label{tab:gait}
\begin{tabular}{lrrcccc}
\toprule
Pathology & $n_2$ & $\widehat K$ & Ranks & Radial & Signs & MBD\\
\midrule
ankle & 250 & 2 & $\le10^{-4}$ & 0.72 & $\le10^{-4}$ & 0.12\\
knee & 354 & 2 & $\le10^{-4}$ & 0.072 & $\le10^{-4}$ & 0.029\\
hip & 266 & 2 & $\le10^{-4}$ & 0.71 & $\le10^{-4}$ & 0.88\\
calcaneus & 215 & 2 & $\le10^{-4}$ & 0.48 & $\le10^{-4}$ & 0.53\\
\bottomrule
\end{tabular}
\space
\end{table}

\Cref{tab:gait} shows the results. \new{The rule selects $\widehat K=\nGaitKhat$ for every pathology; in the subsamples of
\cref{tab:gait-power} the mean of $\widehat K$ is $\nGaitPowerMeanK$. The test thus compares the groups through
their first $\nGaitKhat$ principal component scores (almost always only the first in the subsamples), and the mean
sign functions below are combinations of the first $\nGaitKhat$ principal component functions. The groups are unbalanced ($n_1=\nGaitHC$ against $n_2$ from
$\nGaitC$ to $\nGaitK$): the pooled sample is dominated by the pathological curves, and the signs measure
departures from the center of this pooled law, not from the healthy mean.} The rank test rejects for every pathology with the smallest attainable
$p$-value, and so does its sign part, while neither test based on depth alone rejects at the $1\%$ level; the
band-depth test gives $p=\nGaitMbdKnee$ for knee impairments. The pathological curves are thus not more outlying
than the healthy ones with respect to the pooled distribution: they leave its center in other directions. The
mean sign functions show where (\cref{fig:gait}b): every pathological group has negative mean sign near the two
force peaks, at about $20\%$ and $80\%$ of the stance phase, and positive mean sign at midstance, so pathological
gait flattens the double-hump profile of the vertical force (\cref{fig:gait}a); the push-off peak is reduced most
for calcaneus and ankle impairments, the loading peak most for hip impairments. The conclusions are the same for the three
other references of \cref{subsec:real-ecg} (\cref{subsec:app-real-data}). The energy distance between the curves,
which uses no transport, also rejects and is more powerful in small subsamples; the rank test adds a null
distribution that depends on the reference grid only, and the split into depth and direction.

\FloatBarrier
\section*{Use of AI}
AI, primarily Claude Opus 5.5 and GPT 5.6 SOL, was 
used in developing the theory, software and numerical experiments. 
The authors formulated the research questions, assessed the results
and directed their practical implementation.
The authors take full responsibility for the paper. 

\printbibliography

\appendix
\clearpage
\numberwithin{equation}{section}
\numberwithin{table}{section}
\section{Proofs}
\label{sec:appendix-proofs}

\subsection{Proofs of Section~\ref{sec:naive-sieve}}
\label{sec:app-structural}

\begin{proof}[Proof of \cref{thm:naive-degenerate-main}]
The uniform distribution on $\mathbb S^{K-1}$ satisfies
$\E[\theta^{(K)}(\theta^{(K)})^\top]=I_K/K$, while $\E R^2=1/3$. Consequently, for $h\in H$,
\[
\E\inner{\iK U^{(K)}}{h}^2
=\E R^2\,\frac{\norm{\Pi_Kh}^2}{K}
=\frac{\norm{\Pi_Kh}^2}{3K}\longrightarrow0.
\]
All embedded measures are supported on the closed unit ball of $H$, which is weakly compact. Since $H$ is separable, the weak topology is metrizable on this ball. Every subsequential limit has all its continuous linear images concentrated at zero by the displayed identity, and therefore equals $\delta_0$. This proves weak convergence for the weak topology of $H$.

If the embedded laws had a weak limit for the norm topology, continuity of the linear functionals would force that limit to be $\delta_0$. This is impossible, since $\norm{\iK U^{(K)}}=R$ has the same nondegenerate distribution for every $K$.
\end{proof}

\begin{proof}[Proof of \cref{thm:fixedK-df-main}]
Fix $K$ and write $Z_i=\Pi_KX_i$. For $z=(z_1,\ldots,z_n)$ and $\sigma\in\mathfrak S_n$, put
$C(z,\sigma)=\sum_{i=1}^n\|z_i-u_{\sigma(i)}\|^2$.
For any $\tau\in\mathfrak S_n$, direct reindexing gives
$C(z\circ\tau,\sigma)=C(z,\sigma\circ\tau^{-1})$. Hence, on the set where the minimizing assignment is unique,
$\widehat\sigma(z\circ\tau)=\widehat\sigma(z)\circ\tau$.

To verify uniqueness, let $\sigma\ne\sigma'$. Since both are permutations, the difference
$C(z,\sigma)-C(z,\sigma')$ equals
$2\sum_{i=1}^n\inner{z_i}{u_{\sigma'(i)}-u_{\sigma(i)}}$.
At least one coefficient is nonzero because the grid points are distinct. Condition on all observations except the one having a nonzero coefficient. The event of equality of the two assignment costs is contained in an affine hyperplane for that observation, and therefore has probability zero since $P_K\in\cP^\ell(\R^K)$. There are finitely many pairs of permutations, so the minimizer is almost surely unique.

The projected sample is exchangeable. Thus, for every $\tau\in\mathfrak S_n$,
$\widehat\sigma(Z)\overset d=\widehat\sigma(Z\circ\tau)=\widehat\sigma(Z)\circ\tau$.
Taking $\tau=g^{-1}\circ h$ for arbitrary $g,h\in\mathfrak S_n$ shows that all permutations have equal probability, hence probability $1/n!$. The assigned grid points consequently have the asserted distribution, independently of $P$.
\end{proof}

\begin{lemma}[A block criterion]
\label{lem:block-criterion}
Let $(f_k)$ be an orthonormal basis of $H$, $E_N$ the span of $f_1,\ldots,f_N$, and $P_N$ the orthogonal
projection onto $E_N$. Let $X$ be a random element of $H$ such that, for infinitely many $N$, $P_NX$ and
$X-P_NX$ are independent and $(\inner X{f_1},\ldots,\inner X{f_N})$ has a density on $\R^N$. Then
$\Pp(X\in A)=0$ for every Lipschitz hypersurface $A$.
\end{lemma}

\begin{proof}
Write $A=\{z+\tau(z)w:z\in Z\}$ with $\norm w=1$, $Z=w^\perp$, and $\tau$ an $L$-Lipschitz function, and let
$P_Z$ be the orthogonal projection onto $Z$. With $g(x)=\inner xw-\tau(P_Zx)$, $A=\{g=0\}$ is closed. If $v$ is
a unit vector with $\inner vw>L\norm{P_Zv}$, then $g(x+tv)-g(x+sv)\ge(t-s)(\inner vw-L\norm{P_Zv})>0$ for
$s<t$, so every line in the direction $v$ meets $A$ at most once. Since $P_Nw\to w$, the unit vectors
$v_N=P_Nw/\norm{P_Nw}\in E_N$ satisfy $\inner{v_N}w\to1$ and $\norm{P_Zv_N}\to0$; fix $N$ such that $v_N$ has
this property and the two hypotheses hold. By independence and Fubini's theorem,
$\Pp(X\in A)=\int\Pp(P_NX\in B_\omega)\,d\mathcal L(X-P_NX)(\omega)$, with
$B_\omega=\{y\in E_N:y+\omega\in A\}$. In orthonormal coordinates of $E_N$ whose first vector is $v_N$, every
line parallel to $v_N$ meets $B_\omega$ at most once. Hence $B_\omega$ is Lebesgue-null and
$\Pp(P_NX\in B_\omega)=0$ for every $\omega$.
\end{proof}

\begin{proof}[Proof of \cref{prop:reference-families}]
(i) For every $N$, $(\lambda_1V_1,\ldots,\lambda_NV_N)$ has a density on $\R^N$ and is independent of the remaining
coordinates, so \cref{lem:block-criterion} with $f_k=e_k$ gives $\mu\in\cP^\ell(H)$. Moreover
$\norm U^2\le\frac14\sum_k\lambda_k^2$ and $U\in\mathcal C_\lambda$. If every $V_k$ is symmetric, changing the
signs of any set of coordinates preserves their joint law.

(ii) The element $\zeta=\sum_k\sqrt{\varsigma_k}Z_ke_k$ is centered Gaussian with injective trace-class covariance.
For every $s>0$ and $N$, the first $N$ coordinates of $s\zeta$ have a positive density and are independent of the
others, so $\Pp(s\zeta\in A)=0$ by \cref{lem:block-criterion}. Also $\zeta\ne0$ almost surely. By Tonelli's
theorem, $\E\,\mathrm{Leb}\{s>0:s\zeta\in A\}=\int_0^\infty\Pp(s\zeta\in A)\,ds=0$, so, almost surely, the set
$\{s>0:s\zeta\in A\}$ is Lebesgue-null, and so is $\{r\in(0,1):r\zeta/\norm\zeta\in A\}$. As $R$ is independent
of $\zeta$ and has a density, $\Pp(U\in A)=\E[\Pp(R\zeta/\norm\zeta\in A\mid\zeta)]=0$. Clearly $\norm U\le1$.
Changing the sign of any $Z_k$ preserves the joint law and the denominator.
\end{proof}

\subsection{Proofs of Section~\ref{sec:sample-level}}
\label{subsec:app-population-proofs}

\begin{proof}[Proof of \cref{thm:sieve-convergence-main}]
For $U\sim\mu$, completeness of the basis gives $\iK\Pi_KU\to U$
in norm. Dominated convergence proves
\eqref{eq:reference-projection}. Put $\nu_K:=\iK\#\mu_K$.
These measures have uniformly bounded supports.
Since $\Pi_K$ is surjective and $\iK=\Pi_K^*$,
\begin{equation}\label{eq:app-projected-subgradient}
    \partial(\varphi_K\circ\Pi_K)(x)
       =\iK\bigl(\partial\varphi_K(\Pi_Kx)\bigr).
\end{equation}
One inclusion follows from the subgradient inequality. Conversely,
testing that inequality along $\ker\Pi_K$ shows that a subgradient
belongs to $\operatorname{ran}\iK$; surjectivity gives the reverse
inclusion. Hence the lifted gradient pushes $P$ to $\nu_K$.
Its subgradients are uniformly bounded by the choice of $\varphi_K$.

Apply \cite[Theorem~3.1(i)]{GonzalezSanzHallinSen2023Arxiv} with
fixed source $P$ and target $\nu_K\Rightarrow\mu$. This gives the
assertion against each $h\in H$. For the norm assertion we also
use compactness of a common set containing all subgradient values.
{For a product reference} that set is $\mathcal C_\lambda$:
its tails have squared norm at most
$\frac14\sum_{k>K}\lambda_k^2$, uniformly over the cube.
It is closed and totally bounded, hence compact.
If the uniform norm assertion failed, there would be subgradient
values $y_j$ and population values $z_j$ in this cube with
$\norm{y_j-z_j}\ge\delta>0$ along a subsequence.
Compactness gives norm-convergent further subsequences, whereas
convergence against every $h$ makes their limits equal. This is a
contradiction.

For quantile maps, apply \eqref{eq:app-projected-subgradient} to the
reverse potentials. Their source is $\mu$ and their targets are
$\iK\#P_K\Rightarrow P$. Bounded support of $P$ gives uniformly
bounded subgradients for the Lipschitz representatives. The same
stability theorem applies on the localization sets in the statement.
\end{proof}

\begin{proof}[Proof of \cref{prop:integrated-main}]
Set $T_K:=\iK F_{+,K}\Pi_K$ and $\nu_K:=\iK\#\mu_K$.
By \eqref{eq:app-projected-subgradient}, the coupling
$\gamma_K:=(\Id,T_K)_\#P$ is concentrated on the subdifferential of
a convex function. It is optimal for quadratic cost. By
\eqref{eq:reference-projection}, its marginals converge in $W_2$ to
$P$ and $\mu$. Stability of optimal couplings
\cite[Theorem~5.20]{Villani2009} and uniqueness imply
$\gamma_K\Rightarrow(\Id,\bbF_P)_\#P$.
Uniqueness follows from
\cite[Theorem~2.3 and Corollary~2.7]{GonzalezSanzHallinSen2023Arxiv}:
with a bounded target, a cyclically monotone coupling has a globally
Lipschitz convex potential, which is differentiable $P$-almost
everywhere because $P$ gives no mass to Lipschitz hypersurfaces.

Let $M$ bound the reference support and choose versions with values
in the closed ball of radius $M$. For $\delta>0$, take a bounded
continuous map $g:H\to H$, with $\norm g\le M$, such that
$\int\norm{g-\bbF_P}^2\,dP<\delta$ \corr{(this choice is justified by the fact that
bounded and continuous maps are dense in $L^2(P;H)$; see, e.g. Proposition 3.16 in \cite{AmbrosioDaPratoMennucci2011}).} 
The bounded continuous function
$\min\{\norm{y-g(x)}^2,4M^2\}$ agrees with the squared distance
on the supports of the couplings. Therefore
\[
 \int\norm{y-g(x)}^2\,d\gamma_K
       \longrightarrow\int\norm{\bbF_P-g}^2\,dP.
\]
The first marginal is $P$ for every $K$.
The squared triangle inequality bounds the limsup of the squared
$L^2(P;H)$ error by $4\delta$. Let $\delta\downarrow0$.

For quantiles, put $S_K:=\iK Q_{+,K}\Pi_K$ and consider
$\gamma_K':=(\Id,S_K)_\#\mu$.
Its marginals are $\mu$ and $\iK\#P_K$, and it is optimal by the
subgradient inequality in the projected coordinates. The latter
marginal converges to $P$ in $W_2$. The inverse relation in
\cref{def:ghs-rank} gives uniqueness of the limiting coupling, so
$\gamma_K'\Rightarrow(\Id,\bbQ_P)_\#\mu$.
Moreover,
$\int\norm x^2\,d\gamma_K'(u,x)
=\E\norm{\iK\Pi_KX}^2\to\E\norm X^2$.
Thus the squared second-coordinate norms are uniformly integrable.
For a bounded continuous $g$ approximating $\bbQ_P$ in $L^2(\mu;H)$,
weak convergence and this uniform integrability give
$\int\norm{x-g(u)}^2\,d\gamma_K'\to
\int\norm{\bbQ_P-g}^2\,d\mu$.
The same squared triangle inequality proves the quantile assertion.

The norm is Lipschitz. The normalization $u\mapsto u/\norm u$ is
continuous away from zero, and $\mu(\{0\})=0${, because $\{0\}$ lies in a hyperplane, which is a Lipschitz hypersurface}.
The continuous mapping theorem gives convergence of directions in
probability. Their boundedness gives convergence in $L^2$.
\end{proof}

\begin{proof}[Proof of \cref{thm:diagonal-main}]
\corr{By \eqref{eq:iota-isometry}, \[ \frac1n\sum_{i=1}^n \norm{\widehat{\bbF}_{n,K}(X_i)-\bbF_{P,K}(X_i)}^2 = \frac1n\sum_{i=1}^n \norm{\widehat F_{+,K,n}^{(n)}(Z_i^{(K)}) -F_{+,K}(Z_i^{(K)})}^2. \]
Similarly, since $P_K=\Pi_K\#P$, \[ \int_H \norm{\widehat{\bbF}_{n,K}(x)-\bbF_{P,K}(x)}^2\,dP(x) = \int_{\R^K} \norm{\widehat F_{K,n}^{\mathrm{ext}}(z) -F_{+,K}(z)}^2\,dP_K(z).\]} Fix $K$, put $Z_i=\Pi_KX_i$, and let $M$ bound $\supp\mu_K$.
Take a version of $F_{+,K}$ bounded by $M$.
The empirical law $P_{K,n}$ converges almost surely to $P_K$ in
$W_2$, by the strong law and the characterization in
\cite[Theorem~7.12]{Villani2003}.
The reference hypothesis gives $W_2(\mu_{K,n},\mu_K)\to0$.
The assignment coupling
$\gamma_n:=n^{-1}\sum_i\delta_{(Z_i,u_{\widehat\sigma(i)})}$
is optimal between these marginals. By
\cite[Theorem~5.20]{Villani2009} and uniqueness,
\begin{equation}\label{eq:app-assignment-plan-limit}
    \gamma_n\Rightarrow(\Id,F_{+,K})_\#P_K
    \qquad\text{almost surely}.
\end{equation}

For $\delta>0$, choose a deterministic bounded continuous
$g:\R^K\to\overline B(0,M)$ with
$\int\norm{g-F_{+,K}}^2\,dP_K<\delta$.
By \eqref{eq:app-assignment-plan-limit},
$\int\norm{u-g(z)}^2\,d\gamma_n\to
\int\norm{F_{+,K}-g}^2\,dP_K$.
The strong law also gives
$\int\norm{g-F_{+,K}}^2\,dP_{K,n}\to
\int\norm{g-F_{+,K}}^2\,dP_K$.
Consequently,
\[
 \limsup_n\frac1n\sum_i
   \norm{u_{\widehat\sigma(i)}-F_{+,K}(Z_i)}^2\le4\delta
 \qquad\text{almost surely}.
\]
Apply this argument for $\delta=1/r$, $r\ge1$, on the intersection
of the countably many probability-one events. Bounded convergence
then proves the first limit in
\eqref{eq:fixedK-empirical-consistency}.

For the second limit, subtract $\widehat\varphi_K(0)$ from the dual
potential in \eqref{eq:assignment-extension}. The resulting
potentials vanish at zero and are $M$-Lipschitz.
On the event of \eqref{eq:app-assignment-plan-limit}, every subsequence
has a further subsequence converging uniformly on compact subsets
of $\R^K$ to a finite convex $M$-Lipschitz function $\varphi$,
by the Arzel\`a--Ascoli theorem and a countable exhaustion by balls.

For every $n$, the support of $\gamma_n$ lies in
$\partial\widehat\varphi_K$ by complementary slackness in
\eqref{eq:assignment-dual}. Passing to the limit in the subgradient
inequality shows that the limit in
\eqref{eq:app-assignment-plan-limit} lies in $\partial\varphi$.
For completeness, each point of the support of the limiting coupling
is a limit of support points of a subsequence of $\gamma_n$;
this follows from the portmanteau theorem applied to a decreasing
sequence of open balls. Local uniform convergence of the potentials
then gives the subgradient inequality at that point.

The function $\varphi$ is differentiable $P_K$-almost everywhere
\cite{Zajicek1979}, since $P_K\in\cP^\ell(\R^K)$.
Thus $\nabla\varphi=F_{+,K}$ $P_K$-almost everywhere.
At a differentiability point $z$ of $\varphi$, every limit point of
$\widehat F_{K,n}^{\mathrm{ext}}(z)\in
\partial\widehat\varphi_K(z)$ belongs to
$\partial\varphi(z)=\{F_{+,K}(z)\}$.
These values are bounded by $M$, so they converge to $F_{+,K}(z)$.
Dominated convergence gives convergence in $L^2(P_K)$ along this
subsequence. The argument applies to every subsequence, proving
almost sure $L^2(P_K)$ convergence of the full sequence.
The squared errors are bounded by $4M^2$, which also gives convergence
in expectation.

\corr{For the increasing-dimensional assertion, define \[ \nu_n:=\iota_{K_n}\#\mu_{K_n,n} \] and \[ \gamma_n:=\frac1n\sum_{i=1}^n \delta_{(X_i,\, \iota_{K_n}\widehat F_{+,K_n,n}^{(n)}(\Pi_{K_n}X_i))}. \] The coupling $\gamma_n$ is optimal between the empirical measure $P_n^H=n^{-1}\sum_i\delta_{X_i}$ and $\nu_n$: replacing $X_i$ by its projection changes every squared assignment cost by the term $\norm{X_i-\iota_{K_n}\Pi_{K_n}X_i}^2$, which is independent of the permutation. Since $P_n^H\to P$ almost surely in $W_2$ and $\nu_n\to\mu$ in $W_2$ by assumption, stability and uniqueness of the limiting optimal coupling give \[ \gamma_n\Rightarrow(\Id,\bbF_P)_\#P. \] Using the bounded continuous approximation argument from the fixed-dimensional case and boundedness of the reference support, we obtain \eqref{eq:empirical-hard-consistency}. If $\mu_{K,n}$ is obtained by projecting an $n$-point measure on $H$ converging to $\mu$ in $W_2$, contraction under projection and \eqref{eq:reference-projection} verify the required convergence for every sequence $K_n\to\infty$.}

\corr{Finally, suppose that the lifted reference grids are contained in a common compact set $\mathcal C\subset H$. Normalize the convex potentials of the lifted empirical maps to vanish at the origin. They are equi-Lipschitz; separability and a diagonal argument give, along every subsequence, a further subsequence converging uniformly on compact subsets to a convex Lipschitz potential. The preceding convergence of the assignment couplings and the closedness of the subdifferential identify this limit as a potential of the unique optimal coupling $(\Id,\bbF_P)_\#P$. Hence, at every point where the limiting potential is differentiable, every cluster point of $\widehat{\bbF}_{n,K_n}(x)$ equals $\bbF_P(x)$. Since all these values belong to the compact set $\mathcal C$, this gives \[ \widehat{\bbF}_{n,K_n}(x)\longrightarrow\bbF_P(x) \quad\text{in norm} \] for $P$-almost every $x$. Uniform boundedness and dominated convergence yield \eqref{eq:empirical-extension-joint-consistency}.}
\end{proof}

\begin{proof}[Proof of \cref{thm:quantitative-sieve-main}]
Fix $K$ and abbreviate $T=F_{+,K}=\nabla\varphi$, $L=L_K$, and
$\lambda=\lambda_K$.
The conjugate $\varphi^*$ is $1/L$-strongly convex and has a
$1/\lambda$-Lipschitz gradient. Thus the Fenchel--Young gap
$D(x,y):=\varphi(x)+\varphi^*(y)-\inner xy$ satisfies
\begin{equation}\label{eq:quantitative-fenchel-gap}
    D(x,y)\ge\frac1{2L}\norm{y-T(x)}^2.
\end{equation}
Condition on the observations. Couple $X\sim P_K$ and
$X_n\sim P_{K,n}$ optimally, set $Y=T(X)$, and, conditionally on
$Y$, draw $Y_n$ from an optimal coupling of $\mu_K$ and
$\mu_{K,n}$. The law $\gamma$ of $(X_n,Y_n)$ is feasible for the
empirical optimal transport problem.
The smoothness inequalities for $\varphi$ and $\varphi^*$ give
\[
 D(X_n,Y_n)\le\frac L2\norm{X_n-X}^2
       +\frac1{2\lambda}\norm{Y_n-Y}^2
       +\norm{X_n-X}\norm{Y_n-Y}.
\]
Hence $\int D\,d\gamma\le La_{K,n}^2/2+b_{K,n}^2/(2\lambda)
+a_{K,n}b_{K,n}$.
For fixed marginals, minimizing quadratic cost is equivalent to
minimizing $\int D\,d\pi$. The assignment coupling $\pi_n$ therefore
satisfies $\int D\,d\pi_n\le\int D\,d\gamma$.
Combine this with \eqref{eq:quantitative-fenchel-gap} to obtain
\eqref{eq:quantitative-sieve-empirical}.

The inverse map $\nabla\varphi^*$ is $1/\lambda_K$-Lipschitz and
$1/L_K$-strongly monotone. Apply the same argument with source and
target exchanged. The transposed assignment is optimal for the
reverse problem. This gives \eqref{eq:quantitative-sieve-quantile},
using \eqref{eq:iota-isometry}. \corr{Now, the inequalities in the statement follow from the corresponding projected-space inequalities because $\iK$ is an isometry and $\Pi_K\iK=\Id_{\R^K}$.}
\end{proof}

\begin{proof}[Proof of \cref{cor:quantitative-sieve-hilbert}]
Insert $\iK F_{+,K}(\Pi_KX_i)$, use
$\norm{a+b}^2\le2\norm a^2+2\norm b^2$, and apply
\eqref{eq:quantitative-sieve-empirical}.
The inequality $2a_{K,n}b_{K,n}\le a_{K,n}^2+b_{K,n}^2$ gives
\eqref{eq:quantitative-sieve-hilbert}.

\end{proof}

\begin{proof}[Proof of \cref{cor:geometric-rates}]
Let $J>K$ and write $I_{K,J}z=(z,0)\in\R^J$.
The map $I_{K,J}F_{+,K}\Pi_K\iota_J$ is a gradient of a convex
function and pushes $P_J$ to $I_{K,J}\#\mu_K$.
Apply the Fenchel--Young argument of
\cref{thm:quantitative-sieve-main} with fixed source $P_J$,
population map $F_{+,J}$, and target $I_{K,J}\#\mu_K$.
The argument uses no regularity of the perturbed target.
It gives
\[
 \E\norm{\iK F_{+,K}(\Pi_KX)-\iota_JF_{+,J}(\Pi_JX)}^2
 \le\frac{L_J}{\lambda_J}
       W_2^2(I_{K,J}\#\mu_K,\mu_J)
 \le\frac L\lambda\E\norm{U-\iK\Pi_KU}^2.
\]
Let $J\to\infty$ and use \cref{prop:integrated-main}.
This proves the bound for $A_K$.

We next give a dimension-explicit bound for an empirical measure.
Let $\nu$ be supported in a Euclidean ball of radius $M$ in $\R^d$,
and let $\widehat\nu_n$ be its empirical measure.
Partition a containing cube into $\ell^d$ cells of side $2M/\ell$.
Couple the common mass in each cell first, and then couple the
remaining mass within the support. The cell diameters and the
binomial variance bound give
\[
 \E W_2^2(\widehat\nu_n,\nu)
 \le4M^2\Big(\tfrac d{\ell^2}+
                     \sqrt{\tfrac{\ell^d}{n}}\Big).
\]
Indeed, the expected total absolute difference of cell masses is
at most $\sum_C\sqrt{\nu(C)/n}\le\sqrt{\ell^d/n}$.
Choose $\ell=\lfloor n^{1/(d+4)}\rfloor$ to obtain
\begin{equation}\label{eq:app-dimension-wasserstein}
    \E W_2^2(\widehat\nu_n,\nu)
       \le20M^2(d+1)n^{-2/(d+4)}.
\end{equation}

Write $P_n^H=n^{-1}\sum_i\delta_{X_i}$, and project both $P_n^H$
and $P$ onto their first $d$ coordinates.
The squared triangle inequality, the natural projection couplings,
and \eqref{eq:app-dimension-wasserstein} imply
\[
 \E W_2^2(P_n^H,P)
 \le6C_Pe^{-a_Pd}+60B^2(d+1)n^{-2/(d+4)},
\]
where $\norm X\le B$ almost surely.
\new{Put $s:=\sqrt{\log n}$ and take $d=\lceil s\rceil$. Then
$d+1\le s+2\le2e^{s}$ and $d+4\le s+5$. Since
$2s^2/(s+5)\ge2s-10$, we get
$n^{-2/(d+4)}\le e^{-2s^2/(s+5)}\le e^{10-2s}$, hence
$60B^2(d+1)n^{-2/(d+4)}\le120e^{10}B^2e^{-s}$, while
$6C_Pe^{-a_Pd}\le6C_Pe^{-a_Ps}$. As $c_*\le\min\{a_P,1\}$, this gives
$\E W_2^2(P_n^H,P)\le D_Pe^{-c_*\sqrt{\log n}}$ with $c_0=120e^{10}$.}
The same argument for an iid empirical measure of $\mu$ gives
$\E W_2^2(\widehat\mu_n^H,\mu)\le\new{D_\mu e^{-c_*\sqrt{\log n}}}$.
For each $n$, choose a realization with squared error at most twice
this expectation. The realization can also have distinct projections
at every finite dimension, because every projected reference is
atomless. This gives deterministic measures $\mu_n^H$ with the
stated rate. Their coordinate projections are the required grids.

By contraction, \new{$\E a_{K,n}^2\le D_Pe^{-c_*\sqrt{\log n}}$ and
$\E b_{K,n}^2\le D_\mu e^{-c_*\sqrt{\log n}}$}, uniformly in $K$.
Substituting these estimates and the bound for $A_K$ into \eqref{eq:quantitative-sieve-hilbert} yields \eqref{eq:geometric-total-risk}. \new{If $K_n\ge\lceil\sqrt{\log n}\rceil$, then $e^{-a_\mu K_n}\le e^{-c_*\sqrt{\log n}}$ because $c_*\le a_\mu$; this gives the final assertion.}
\end{proof}

\begin{proof}[Verification of \cref{ex:perturbation}]
The function $h$ is continuously differentiable with $\abs{h'}\le1$ and $h(\pm1/2)=0$. Hence
$t_k'=1+\varepsilon h'(\cdot/\lambda_k)\in[1-\varepsilon,1+\varepsilon]$, $t_k$ is a bijection of $\R$, and it maps
$[-\lambda_k/2,\lambda_k/2]$ onto itself. Thus $\inner X{e_k}=\lambda_kW_k$ with $W_k=V_k+\varepsilon h(V_k)$,
where $V_k=\xi_k/\lambda_k$ is uniform; the $W_k$ are independent with densities on $[-1/2,1/2]$, so $P$ is a
product law as in \cref{prop:reference-families}(i). Hence $P\in\cP^\ell(H)$ and $\norm X\le M$, with
$M^2=\frac14\sum_k\lambda_k^2=\{4(1-\rho^2)\}^{-1}$, the same bound as for $\mu$.

The projection commutes with the coordinatewise map, so $P_K=T_K\#\mu_K$. The map $T_K$ is the gradient of the
convex function $z\mapsto\sum_{k\le K}\int_0^{z_k}t_k$, and $\mu_K$ is absolutely continuous, so $T_K$ is the
quantile map $Q_{+,K}$ by McCann's theorem \cite{McCann1995}, and $F_{+,K}=T_K^{-1}$. This inverse is defined on
$\R^K$, is the gradient of a differentiable convex function, and its Jacobian is diagonal with entries in
$[1/(1+\varepsilon),1/(1-\varepsilon)]$, which gives \eqref{eq:projected-strong-monotonicity} with the stated
constants. \corr{The coordinatewise map $T(u):=\sum_{k\ge1}t_k(u_k)e_k$ is the gradient of the convex function $ u\mapsto \sum_{k\ge1}\int_0^{u_k}t_k(s)\,ds$,  which is finite on $H$, and satisfies $T_\#\mu=P$. By uniqueness, $T=\bbQ_P$ $\mu$-almost everywhere. The almost-everywhere inverse relationship between $\bbQ_P$ and $\bbF_P$ therefore gives $\bbF_P(X)=U$.} %

Finally, $\E\norm{U-\iK\Pi_KU}^2=\frac1{12}\sum_{k>K}\lambda_k^2=\rho^{2K}/\{12(1-\rho^2)\}$ and
$\E\norm{X-\iK\Pi_KX}^2\le\frac14\sum_{k>K}\lambda_k^2=\rho^{2K}/\{4(1-\rho^2)\}$. Since
$\iK F_{+,K}(\Pi_KX)-\bbF_P(X)=-\sum_{k>K}\xi_ke_k$, the projection error $A_K$ equals the first of these tails.
\end{proof}

\begin{proof}[Proof of \cref{prop:estimated-basis-main}]
Let $\widehat\mu$ be the reference constructed in the
estimated basis, and put
$\bar u_K:=\sup\{\norm u:u\in\supp\mu_K\}$.
All expectations involving a fresh observation $X\sim P$
are conditional on the independent basis sample $\cI_0$.
Write $\mathcal T_K(n_0):=
\int\norm{\widehat\iota_K\widehat F_{+,K}(\widehat\Pi_Kx)
-\iK F_{+,K}(\Pi_Kx)}^2\,dP(x)$ for the conditional squared error.

\smallskip
\noindent\emph{(i).}
\corr{By the construction of the reference and \cref{ass:sign-invariance}, the coordinates of $\hat\mu$ in the estimated basis have the same law as those of $\mu$ in the population basis.}
For the cubic reference this is the law of
$(\lambda_kV_k)_{k\ge1}$, and for the ball reference
it is the law of
\[
    R\frac{(\sqrt{\varsigma_k}Z_k)_{k\ge1}}
    {(\sum_{j\ge1}\varsigma_jZ_j^2)^{1/2}}.
\]
Consequently, $\widehat\Pi_K\#\widehat\mu=\mu_K$
for every realization of $\cI_0$.

{The coefficient law is invariant under coordinate
sign changes by \cref{ass:sign-invariance}.} {For the two references of \cref{subsec:pullback},}
replacing any $V_k$ or $Z_k$
by its negative preserves the joint distribution,
and the denominator of the ball reference is unchanged.

Let $J$ be a diagonal matrix with entries in
$\{-1,1\}$. If $F_G=\nabla\varphi$ pushes
$G\in\cP^\ell(\R^K)$ to $\mu_K$, then
$J\nabla\varphi(J\cdot)$ is the gradient of the
convex function $\varphi(J\cdot)$ and pushes
$J\#G$ to $\mu_K$. By uniqueness
\cite[Theorem~2.3]{GonzalezSanzHallinSen2023Arxiv},
\begin{equation}\label{eq:app-fpca-reflection}
    F_{J\#G}=JF_GJ
    \qquad J\#G\text{-almost everywhere}.
\end{equation}
Thus the reconstructed population map does not
depend on the signs of the eigenfunctions.

\smallskip
\noindent\emph{(ii).}
Conditionally on $\cI_0$, the projection
$\widehat\Pi_K$ is fixed. The inverse image of a
Lipschitz hypersurface in $\R^K$ under this
projection is a Lipschitz hypersurface in $H$.
Hence $\widehat P_K\in\cP^\ell(\R^K)$.

The fitting and calibration samples are independent
of $\cI_0$, so their estimated coordinates are iid
with law $\widehat P_K$, conditionally on $\cI_0$.
Moreover, the reference law $\mu_K$ and its grids
do not depend on $\cI_0$, by (i).
The fixed-dimensional results therefore apply
conditionally. In particular,
\cref{thm:fixedK-df-main} gives the conditional
distribution-free property. Integrating over
$\cI_0$ proves the unconditional assertion.

\smallskip
\noindent\emph{(iii).}
Put $\Delta_k:=\eta_k\widehat e_k-e_k$.
The pair $(J\widehat\Pi_KX,\Pi_KX)$ is a coupling
of $J\#\widehat P_K$ and $P_K$. Consequently,
\begin{equation}\label{eq:app-fpca-wasserstein}
\begin{aligned}
W_2^2(J\#\widehat P_K,P_K)
&\le \E\norm{J\widehat\Pi_KX-\Pi_KX}^2=\sum_{k=1}^K\E\inner{X}{\Delta_k}^2\\
&=\sum_{k=1}^K\inner{\Sigma\Delta_k}{\Delta_k}\le\norm{\Sigma}_{\mathrm{op}}
    \sum_{k=1}^K\norm{\Delta_k}^2.
\end{aligned}
\end{equation}

For $k\le K$, the eigenvalue $\vartheta_k$ is
simple. By the eigenfunction perturbation bound
\cite[Lemma~4.3]{Bosq2000} and
\cite[Lemma~2.3]{HorvathKokoszka2012},
\[
    \norm{\Delta_k}^2
    \le
    \frac{8\|{\widehat\Gamma-\Gamma}\|_{\mathrm{op}}^2}
         {\mathrm{sep}_k^2}.
\]
The sign convention also gives
$\norm{\Delta_k}^2
=2-2\abs{\inner{\widehat e_k}{e_k}}\le2$.
Substitution into \eqref{eq:app-fpca-wasserstein}
proves the asserted bound.

For the rate, let $\mathfrak m=\E X$ and write
\[
    \widehat\Gamma
    =\widehat\Gamma_0
    -(\widehat{\mathfrak m}-\mathfrak m)
     \otimes(\widehat{\mathfrak m}-\mathfrak m),
\]
where $\widehat\Gamma_0$ is the empirical
covariance centered at $\mathfrak m$.
If $\E\norm X^4<\infty$, then
\[
    \E\|{\widehat\Gamma_0-\Gamma}\|_{\mathrm{HS}}^2
    \le \frac{\E\|{X-\mathfrak m}\|^4}{n_0},
\]
and
$\|{\widehat{\mathfrak m}-\mathfrak m}\|^2
=O_P(n_0^{-1})$; see
\cite[Theorems~2.3 and~2.5]{HorvathKokoszka2012}.
Since
$\|A_{\mathrm{op}}\|\le \| A\|_{\mathrm{HS}}$,
we obtain
$\|{\widehat\Gamma-\Gamma}\|_{\mathrm{op}}
=O_P(n_0^{-1/2})$.
For fixed $K$, the bound in (iii) is therefore
$O_P(n_0^{-1})$.

\smallskip
\noindent\emph{(iv).}
We first prove convergence for a deterministic
sequence of estimated orthonormal $K$-frames
satisfying
\begin{equation}\label{eq:app-fpca-frame}
    \sum_{k=1}^K\|{\Delta_k}\|^2\longrightarrow0.
\end{equation}
Write $Y:=\Pi_KX$ and
$\widetilde Y:=J\widehat\Pi_KX$.
By \eqref{eq:app-fpca-wasserstein},
\[
    \E\|{\widetilde Y-Y}\|^2\longrightarrow0.
\]
Let $\widetilde F_K$ be the population optimal
transport map from $J\#\widehat P_K$ to $\mu_K$.
By \eqref{eq:app-fpca-reflection},
$\widetilde F_K=J\widehat F_{+,K}J$.
Set $V:=\widetilde F_K(\widetilde Y)$.
Since $\iK$ is an isometry,
$$\norm{\widehat\iota_K\widehat F_{+,K}
       (\widehat\Pi_KX)
       -\iK F_{+,K}(Y)}\leq
\norm{(\widehat\iota_KJ-\iK)V}
+\norm{V-F_{+,K}(Y)}.
$$
The first term is bounded by
\[
    \bar u_K
    \Big(\sum_{k=1}^K\norm{\Delta_k}^2\Big)^{1/2},
\]
which tends to zero by \eqref{eq:app-fpca-frame}. We show that the second term converges to zero
in $L^2(P)$. The law
\[
    \gamma:=
    (\Id,\widetilde F_K)_\#(J\#\widehat P_K)
\]
is an optimal coupling between
$J\#\widehat P_K$ and $\mu_K$.
By \eqref{eq:app-fpca-wasserstein}, its first
marginal converges to $P_K$ in $W_2$, while
its second marginal is fixed.
The stability of optimal couplings
\cite[Theorem~5.20]{Villani2009} implies that
every weak limit of $\gamma$ is optimal
between $P_K$ and $\mu_K$.
By uniqueness
\cite[Theorem~2.3]{GonzalezSanzHallinSen2023Arxiv},
\[
    \gamma\Rightarrow
    (\Id,F_{+,K})_\#P_K.
\]
Since $\widetilde Y-Y\to0$ in probability,
it follows that
\[
    (Y,V)\Rightarrow(Y,F_{+,K}(Y)).
\]
We now pass to mean-square convergence.
Choose a bounded continuous
$g:\R^K\to\R^K$, with $\norm g\le\bar u_K$,
such that
\[
    \E\norm{g(Y)-F_{+,K}(Y)}^2<\delta.
\]
Such a function exists by Lusin's theorem and
the Tietze extension theorem.
Since $V$ and $F_{+,K}(Y)$ are bounded by
$\bar u_K$, weak convergence gives
\[
    \E\norm{V-g(Y)}^2
    \longrightarrow
    \E\norm{F_{+,K}(Y)-g(Y)}^2.
\]
The inequality
$\norm{a+b}^2\le2\norm a^2+2\norm b^2$
therefore yields
\[
    \limsup
    \E\norm{V-F_{+,K}(Y)}^2
    \le4\delta.
\]
Letting $\delta\downarrow0$ proves
$\E\norm{V-F_{+,K}(Y)}^2\to0$.
Together with \eqref{eq:app-fpca-frame}, this
establishes the fixed-$K$ assertion for every
deterministic sequence of frames satisfying
\eqref{eq:app-fpca-frame}.

The argument also applies to any sequence of orthonormal frames
converging to a fixed frame, with that frame as the limit basis.
Thus the reconstructed population map is continuous as an
$L^2(P;H)$-valued function of the frame. In particular,
$\mathcal T_K(n_0)$ is measurable.

We return to the estimated FPCA basis.
Since $\E\| X\|^2<\infty$, the law of large
numbers in the Hilbert space of
Hilbert--Schmidt operators gives
$\|{\widehat\Gamma-\Gamma}\|_{\mathrm{op}}\to0$
in probability, and almost surely for nested
basis samples. \corr{For every fixed $K$, item (iii) implies \[ \sum_{k=1}^K\|{\Delta_k}\|^2\longrightarrow0 \] in probability. The diagonal construction below selects a sufficiently slowly increasing sequence $K(n_0)$ for which the approximation error still converges to zero.}
The deterministic argument and the subsequence
characterization of convergence in probability
therefore imply
\[
    \mathcal T_K(n_0)\longrightarrow0
    \qquad\text{in probability}.
\]
For nested basis samples, the convergence holds
almost surely.

Finally, by \cref{prop:integrated-main},
\[
    S(K)^2:=
    \E\norm{\iK F_{+,K}(\Pi_KX)-\bbF_P(X)}^2
    \longrightarrow0.
\]
For every $K$, we have also proved
$\mathcal T_K(n_0)\to0$ in probability.
Choose increasing integers $N_K$ such that
\[
    \sup_{n_0\ge N_K}
    \Pp\{\mathcal T_K(n_0)>1/K\}<1/K.
\]
Set $K(n_0):=\max\{K:N_K\le n_0\}$,
with $K(n_0)=1$ before $N_1$.
Then $K(n_0)\to\infty$ and
$\mathcal T_{K(n_0)}(n_0)\to0$ in probability. Now, by the squared triangle inequality,
$$
\E\Bigl[
\norm{\widehat\iota_{K(n_0)}
\widehat F_{+,K(n_0)}
(\widehat\Pi_{K(n_0)}X)
-\bbF_P(X)}^2
\Bigm|\cI_0\Bigr]
\le
2\mathcal T_{K(n_0)}(n_0)
+2S(K(n_0))^2
\longrightarrow0
$$
in probability, completing the proof.
\end{proof}

\begin{proof}[Proof of \cref{prop:rt-df-main}]
Under $H_0$, the pooled observations are exchangeable.
Permutation-invariant preprocessing makes the coefficient vectors
permutation-equivariant. Uniqueness of the assignment then gives
$\widehat\sigma(X\circ\tau)=\widehat\sigma(X)\circ\tau$ for every
permutation $\tau$, by the cost identity in the proof of
\cref{thm:fixedK-df-main}.
Thus the law of $\widehat\sigma$ is invariant under composition by
any permutation, and is uniform. {If the dimension is chosen from a random split given by an independent
uniform permutation $\pi$ of the indices, replacing $(X,\pi)$ by $(X\circ\tau,\tau^{-1}\circ\pi)$ preserves
their joint law and the two subsamples, hence the chosen dimension, while the assignment at that dimension is
equivariant; the same argument applies.} This proves the null law of the
ranks and the level assertion. Randomization at the critical value
gives size $\alpha$.
\end{proof}

\begin{proof}[Proof of \cref{thm:rt-coherent}]
At fixed $K$, the pooled empirical measure converges in $W_2$ to
$\Lambda_K$: apply the strong law separately in the two samples and
use $n_1/N\to\theta$.
The argument for \eqref{eq:app-assignment-plan-limit} gives
convergence of the pooled assignment coupling to
$(\Id,F_{+,K}^\Lambda)_\#\Lambda_K$.
The continuous approximation argument in the proof of
\cref{thm:diagonal-main}, with the strong law in each group, gives
\begin{equation}\label{eq:app-pooled-rank-error}
    \frac1N\sum_i\norm{R_i-F_{+,K}^\Lambda(\Pi_KX_i)}^2
       \longrightarrow0\qquad\text{in probability}.
\end{equation}
Replacing each rank by its population value changes each pairwise
distance by at most the sum of the two rank errors. Since the group
proportions stay positive, \eqref{eq:app-pooled-rank-error} shows that
the change in \eqref{eq:rank-energy-sieve} is $o_P(1)$.
The resulting bounded one- and two-sample $V$-statistics converge to
$\mathcal E_K$.
The reverse quantile map is an almost everywhere inverse of
$F_{+,K}^\Lambda$. As $P_K,Q_K\ll\Lambda_K$, equality of their rank
laws is equivalent to $P_K=Q_K$.
Equation~\eqref{eq:energy-distance} therefore gives the stated
positivity criterion.

Changing either argument of the energy distance changes its value
by at most four times the $W_1$ distance between the old and new
argument; apply the triangle inequality to its three expectations.
Put
$S_\Lambda(K)^2=\int\norm{\iK F_{+,K}^\Lambda\Pi_K-\bbF_\Lambda}^2\,d\Lambda$.
Since $\theta P\le\Lambda$ and $(1-\theta)Q\le\Lambda$,
\[
    |\mathcal E_K-\mathcal E_\infty|
       \le4\bigl(\theta^{-1/2}+(1-\theta)^{-1/2}\bigr)S_\Lambda(K)
       \longrightarrow0
\]
by \cref{prop:integrated-main}.
The inverse relation for $\bbF_\Lambda$ gives equality of its two
image laws only when $P=Q$.
The strong negative type of a separable Hilbert space
\cite{Lyons2013} gives $\mathcal E_\infty>0$ for $P\ne Q$.

For increasing $K_N$, put
$\nu_N=N^{-1}\sum_j\delta_{\iota_{K_N}\Pi_{K_N}v_{j,N}}$.
Contraction and \eqref{eq:reference-projection} give
$W_2(\nu_N,\mu)\to0$.
The pooled empirical law $\widehat\Lambda_N$ on $H$ converges to
$\Lambda$ in $W_2$. The coupling
$\gamma_N=N^{-1}\sum_i\delta_{(X_i,\iota_{K_N}R_i)}$ is optimal
between $\widehat\Lambda_N$ and $\nu_N$: the squared distance from
$X_i$ to its projection adds a term independent of the assignment.
Stability and uniqueness give
$\gamma_N\Rightarrow(\Id,\bbF_\Lambda)_\#\Lambda$ in probability.

Approximate $\bbF_\Lambda$ in $L^2(\Lambda;H)$ by a bounded
continuous map as in the proof of \cref{prop:integrated-main}.
The strong law for the two empirical groups and boundedness of the
reference give
$N^{-1}\sum_i\norm{\iota_{K_N}R_i-\bbF_\Lambda(X_i)}^2\to0$
in probability. The same pairwise-distance argument gives
$\mathsf E_N\to\mathcal E_\infty$.

Finally, let $R$ bound the norm of the reference points. Under a
uniform permutation of any such grid,
\[
    \E_\pi\mathsf E_N^0
       =\left(\tfrac1{n_1}+\tfrac1{n_2}\right)
         \tfrac1{N(N-1)}\sum_{j\ne l}\norm{u_j-u_l}
       \le2R\left(\tfrac1{n_1}+\tfrac1{n_2}\right).
\]
The statistic is nonnegative. Markov's inequality gives
$c_{N,\alpha}=O(N^{-1})$, at fixed or increasing dimension.
Combined with a positive limit of the statistic, this proves
consistency.
\end{proof}

\subsection{Proofs of Section~\ref{subsec:tuning}}
\label{sec:app-tuning}

\begin{proof}[Proof of \cref{thm:dimension-selection}]
Condition on the training sample. Every $a_i^K$ and $b_j$ has norm
at most $R$. Changing one validation observation changes
$\widehat D(K)$ by at most $8R/n_v$; changing one reference draw
changes it by at most $8R/m_v$.
The bounded-differences inequality gives
\[
    \Pp\{|\widehat D(K)-\E\widehat D(K)|\ge t\mid\text{training sample}\}
       \le2\exp\{-t^2/(32R^2h)\}.
\]
The diagonal terms vanish, so
$0\le\E\widehat D(K)-D(K)\le2Rh$.
A union bound proves \eqref{eq:validation-uniform-bound}.
On that event, \eqref{eq:tuning-parsimony} implies
\eqref{eq:validation-oracle-bound} by adding and subtracting
$\widehat D$ twice.

We verify the stability needed for consistency.
Let $G_j$ be any sequence of gradients of finite convex functions,
with values bounded by $R$ $P_T$-almost everywhere, such that
$\ED(G_j\#P_T,\mu_T)\to0$.
All image laws are supported on a compact ball of $\R^T$.
Every subsequential limit equals $\mu_T$, by continuity and
positivity of the energy distance. Thus $G_j\#P_T\Rightarrow\mu_T$.
The couplings $(\Id,G_j)_\#P_T$ are tight and their limits have
cyclically monotone support. The unique such coupling between
$P_T$ and $\mu_T$ is $(\Id,F_{+,T})_\#P_T$.
The bounded continuous approximation argument in the proof of
\cref{prop:integrated-main} now gives
\begin{equation}\label{eq:app-selection-stability}
    \int\norm{G_j-F_{+,T}}^2\,dP_T\longrightarrow0.
\end{equation}
This also applies to almost everywhere gradients with bounded
range, by choosing a convex Lipschitz representative.

For any coupling $(Y,Z)$ of two laws,
$\ED(\mathcal L(Y),\mathcal L(Z))\le2\E\norm{Y-Z}$,
by the triangle inequality. A candidate consistent in $L^2(P_T)$
therefore has $D(K)\to0$ in probability.
Equation~\eqref{eq:validation-oracle-bound} and the assumed growth
of the validation samples give $D(\widehat K)\to0$ in probability.
Every subsequence has a further subsequence on which this convergence
holds almost surely. Apply \eqref{eq:app-selection-stability}
pathwise along that subsequence. This proves
\eqref{eq:selected-map-consistency}.
When $T\in\mathcal K_n$, the full-dimensional candidate is
consistent by \eqref{eq:fixedK-empirical-consistency}.
\end{proof}

\section{Simulations}
\label{sec:app-simulation}

\subsection{Dimension selection and basis comparison}
\label{subsec:app-selection-design}

The models and sample sizes are specified in \cref{sec:illustration}.
{The command \texttt{python} \path{reproduce/paper.py} \texttt{selection} of the \texttt{hilbertquantiles} package
(\cref{subsec:app-software}) generates the observations, computes the assignments and their dual extensions
(\texttt{AssignmentRankMap}), evaluates the criterion (\texttt{energy\_distance}) and the tolerance
(\texttt{reference\_tolerance}) for each model, sample size, basis, replication and candidate dimension, and writes
the mean selected dimensions and errors to \path{output/selection.json}.}

Optimal assignments are computed with
\texttt{scipy.optimize.linear\_sum\_assignment}.
For the extension, we solve the dual inequalities using complementary
slackness. If observation $i(a)$ is assigned to grid point $u_a$,
set $w_{aj}=\inner{z_{i(a)}}{u_j-u_a}$.
The target dual values satisfy $b_j\ge b_a+w_{aj}$.
They are computed as longest-path values from an added vertex with
zero-weight edges to all grid vertices, followed by the normalization
$b_1=0$. The assignment optimum rules out positive cycles.
We verify every dual inequality and equality of the primal and dual
objectives before evaluating \eqref{eq:assignment-extension}.
Across the reported fits, the largest absolute duality gap and
constraint violation are both below $2\cdot10^{-16}$.

All coordinates of a reference vector are generated once and then
projected for each $K$. For the reversed basis, both data and reference
coordinates are reversed. Thus this comparison changes the order of
the subspaces while keeping the full reference measure fixed.
For FPCA, we compute the covariance on the independent basis sample
and fix each eigenvector sign by its largest absolute coordinate.
The reference widths $k^{-1}$ are assigned to the ordered estimated
eigenvectors, as in \cref{prop:estimated-basis-main}.

The validation and test samples are independent of the training sample
and of the basis sample. The $100$ reference pairs used for the
tolerance are also independent of the data. The same tolerance is
used for all candidates. All random seeds are fixed before the
experiments. Monte Carlo standard errors for the mean rank errors
in \cref{tab:selection-K,tab:basis-comparison} are below $0.006$.
{With the seeds fixed in that script, it reproduces \cref{tab:selection-K,tab:basis-comparison}: over
$\nCheckReps$ replications the mean selected dimensions differ from the tabulated ones by at most $\nCheckKDiff$ and
the mean errors by at most $\nCheckErrDiff$.} \new{The same command computes the quantile errors of
\cref{tab:quantile-errors}, which differ from the tabulated ones by at most $\nCheckQuantDiff$.}

\begin{table}[t]
\centering\small
\setlength{\tabcolsep}{5pt}
\caption{Effect of the basis on relative squared rank error. Results
use the same $100$ replications as \cref{tab:selection-K}.
The selected columns use the direct minimum and tolerance rules.}
\label{tab:basis-comparison}
\begin{tabular}{llrcccc}
\toprule
Model & Basis & $n$ & $K=1$ & $K=8$ & Minimum & Tolerance\\
\midrule
Affine & Ordered & 64 & 0.386 & 0.296 & 0.273 & 0.262\\
Affine & Reversed & 64 & 0.990 & 0.299 & 0.299 & 0.299\\
Affine & FPCA & 64 & 0.382 & 0.289 & 0.269 & 0.258\\
Affine & Ordered & 128 & 0.366 & 0.221 & 0.208 & 0.213\\
Affine & Reversed & 128 & 0.990 & 0.222 & 0.222 & 0.222\\
Affine & FPCA & 128 & 0.366 & 0.222 & 0.210 & 0.213\\
\addlinespace
Block & Ordered & 64 & 0.389 & 0.298 & 0.271 & 0.262\\
Block & Reversed & 64 & 0.990 & 0.302 & 0.302 & 0.302\\
Block & FPCA & 64 & 0.384 & 0.298 & 0.273 & 0.262\\
Block & Ordered & 128 & 0.366 & 0.224 & 0.213 & 0.211\\
Block & Reversed & 128 & 0.990 & 0.225 & 0.225 & 0.225\\
Block & FPCA & 128 & 0.370 & 0.232 & 0.216 & 0.218\\
\bottomrule
\end{tabular}
\end{table}

\subsection{Two-sample rank tests}
\label{subsec:app-tests}

We retain the two-sample experiment with dimensions up to $K=64$.
The curves have $64$ Fourier coefficients and are observed at $128$
equally spaced points. Their coefficients are $c_k=\xi_ks_k$,
where the $\xi_k$ are independent standard Gaussian or centered
exponential variables, and $s_k=k^{-1}$ or $s_k=k^{-1/2}$.
The shift alternative adds $0.25$ to $c_2$, the reflection alternative
changes the sign of all coefficients, and the high-frequency
alternative adds $0.25$ to $c_8$ in the second sample.

The samples have sizes $n_1=n_2=100$. Each configuration uses $400$
replications and $499$ label permutations, with $p$-value
$(1+\#\{b:T_b\ge T_0\})/500$.
The FPCA basis is estimated from the pooled sample; its signs are
fixed by making the largest absolute grid value positive.
The ball grid uses the first $K$ coordinates of
$R\zeta/\norm\zeta$, with $\zeta\in\R^{256}$ having independent
Gaussian coordinates of variances $k^{-2}$ and
$R\sim\mathrm{Unif}(0,1)$ independent.
One grid of $N=200$ points is drawn for each $K$ and kept fixed across
replications. The spherical grid uses $R\theta^{(K)}$.
The whitened comparison standardizes the pooled scores before the
spherical-reference assignment. The remaining comparisons use the
energy distance of the FPCA coefficients and of the recorded curves.

The results in \cref{tab:rank-tests-K64} are the recorded results of
this experiment. \new{The command \texttt{python} \path{reproduce/paper.py} \texttt{ranktests} of the \texttt{hilbertquantiles}
package repeats it with the same samples and permutations, and gives the same p-values for the energy tests. Its
reference grids are drawn with another random number generator, and the power of the rank tests at a given $K$
changes with the grid; in a check on the Gaussian shift design the pattern across $K$ was the same.}

\begingroup
\footnotesize
\setlength{\tabcolsep}{4pt}
\setlength{\LTleft}{\fill}
\setlength{\LTright}{\fill}

\begin{longtable}{@{}llrccccc@{}}
\caption{Rejection frequencies at level $0.05$ for
projection dimensions up to $K=64$. Results are based on
$400$ replications and $499$ permutations.
The columns report the spherical (sph.), ball (ball),
and whitened spherical (whit.) rank tests, and the
energy-distance tests based on coefficients (coef.)
and curves (curve). Monte Carlo standard errors
are at most $0.025$.}
\label{tab:rank-tests-K64}\\

\toprule
decay & design & $K$ & sph. & ball & whit. & coef. & curve\\
\midrule
\endfirsthead

\multicolumn{8}{l}{\textit{Table continued}}\\
\toprule
decay & design & $K$ & sph. & ball & whit. & coef. & curve\\
\midrule
\endhead

\midrule
\multicolumn{8}{r}{\textit{Continued on next page}}\\
\endfoot

\bottomrule
\endlastfoot

matched & Gaussian, null & 2 & 0.05 & 0.05 & 0.06 & 0.04 & 0.05\\*
 & & 4 & 0.04 & 0.04 & 0.04 & 0.04 & 0.05\\*
 & & 8 & 0.03 & 0.04 & 0.04 & 0.04 & 0.05\\*
 & & 16 & 0.05 & 0.04 & 0.04 & 0.04 & 0.05\\*
 & & 32 & 0.06 & 0.05 & 0.06 & 0.05 & 0.05\\*
 & & 64 & 0.04 & 0.05 & 0.04 & 0.05 & 0.05\\
\addlinespace

matched & skewed, null & 2 & 0.06 & 0.04 & 0.06 & 0.06 & 0.05\\*
 & & 4 & 0.06 & 0.06 & 0.04 & 0.05 & 0.05\\*
 & & 8 & 0.06 & 0.05 & 0.04 & 0.06 & 0.05\\*
 & & 16 & 0.06 & 0.05 & 0.04 & 0.05 & 0.05\\*
 & & 32 & 0.04 & 0.05 & 0.04 & 0.05 & 0.05\\*
 & & 64 & 0.03 & 0.04 & 0.04 & 0.05 & 0.05\\
\addlinespace

matched & Gaussian, shift & 2 & 0.83 & 0.56 & 0.83 & 0.59 & 0.57\\*
 & & 4 & 0.69 & 0.56 & 0.69 & 0.58 & 0.57\\*
 & & 8 & 0.54 & 0.36 & 0.38 & 0.58 & 0.57\\*
 & & 16 & 0.35 & 0.51 & 0.17 & 0.57 & 0.57\\*
 & & 32 & 0.14 & 0.46 & 0.08 & 0.57 & 0.57\\*
 & & 64 & 0.07 & 0.52 & 0.06 & 0.57 & 0.57\\
\addlinespace

matched & skewed, shift & 2 & 1.00 & 0.99 & 1.00 & 0.86 & 0.76\\*
 & & 4 & 0.98 & 0.95 & 0.98 & 0.81 & 0.76\\*
 & & 8 & 0.92 & 0.85 & 0.70 & 0.78 & 0.76\\*
 & & 16 & 0.68 & 0.93 & 0.18 & 0.78 & 0.76\\*
 & & 32 & 0.32 & 0.90 & 0.07 & 0.76 & 0.76\\*
 & & 64 & 0.16 & 0.92 & 0.05 & 0.76 & 0.76\\
\addlinespace

matched & skewed, mirror & 2 & 0.95 & 0.97 & 0.96 & 1.00 & 0.99\\*
 & & 4 & 0.27 & 0.59 & 0.28 & 1.00 & 0.99\\*
 & & 8 & 0.05 & 0.60 & 0.04 & 1.00 & 0.99\\*
 & & 16 & 0.09 & 0.56 & 0.06 & 0.99 & 0.99\\*
 & & 32 & 0.07 & 0.59 & 0.05 & 0.99 & 0.99\\*
 & & 64 & 0.10 & 0.60 & 0.04 & 0.99 & 0.99\\
\addlinespace

matched & Gaussian, high-frequency & 2 & 0.06 & 0.06 & 0.07 & 0.06 & 0.87\\*
 & & 4 & 0.16 & 0.07 & 0.17 & 0.07 & 0.87\\*
 & & 8 & 1.00 & 0.19 & 1.00 & 0.90 & 0.87\\*
 & & 16 & 0.91 & 0.12 & 0.92 & 0.88 & 0.87\\*
 & & 32 & 0.73 & 0.11 & 0.33 & 0.88 & 0.87\\*
 & & 64 & 0.20 & 0.14 & 0.06 & 0.87 & 0.87\\
\addlinespace

slow & Gaussian, null & 2 & 0.06 & 0.06 & 0.05 & 0.06 & 0.06\\*
 & & 4 & 0.06 & 0.06 & 0.05 & 0.07 & 0.06\\*
 & & 8 & 0.05 & 0.06 & 0.04 & 0.07 & 0.06\\*
 & & 16 & 0.07 & 0.06 & 0.04 & 0.07 & 0.06\\*
 & & 32 & 0.07 & 0.06 & 0.07 & 0.06 & 0.06\\*
 & & 64 & 0.05 & 0.07 & 0.05 & 0.06 & 0.06\\
\addlinespace

slow & Gaussian, shift & 2 & 0.47 & 0.25 & 0.47 & 0.41 & 0.39\\*
 & & 4 & 0.34 & 0.24 & 0.35 & 0.39 & 0.39\\*
 & & 8 & 0.19 & 0.17 & 0.18 & 0.40 & 0.39\\*
 & & 16 & 0.14 & 0.21 & 0.09 & 0.38 & 0.39\\*
 & & 32 & 0.05 & 0.18 & 0.06 & 0.39 & 0.39\\*
 & & 64 & 0.06 & 0.21 & 0.05 & 0.39 & 0.39\\
\addlinespace

slow & skewed, mirror & 2 & 0.93 & 0.95 & 0.94 & 1.00 & 0.37\\*
 & & 4 & 0.22 & 0.56 & 0.22 & 1.00 & 0.37\\*
 & & 8 & 0.08 & 0.55 & 0.07 & 0.95 & 0.37\\*
 & & 16 & 0.05 & 0.51 & 0.07 & 0.72 & 0.37\\*
 & & 32 & 0.05 & 0.56 & 0.07 & 0.48 & 0.37\\*
 & & 64 & 0.06 & 0.56 & 0.06 & 0.37 & 0.37\\
\addlinespace

slow & Gaussian, high-frequency & 2 & 0.07 & 0.06 & 0.06 & 0.07 & 0.40\\*
 & & 4 & 0.08 & 0.07 & 0.08 & 0.06 & 0.40\\*
 & & 8 & 0.35 & 0.07 & 0.48 & 0.41 & 0.40\\*
 & & 16 & 0.18 & 0.07 & 0.20 & 0.43 & 0.40\\*
 & & 32 & 0.10 & 0.07 & 0.10 & 0.41 & 0.40\\*
 & & 64 & 0.07 & 0.08 & 0.07 & 0.40 & 0.40\\

\end{longtable}
\endgroup

\subsection{The example of Section 4}
\label{subsec:app-example}

We simulate \cref{ex:perturbation} with $\rho=\nGeoRho$ and $\varepsilon=\nGeoEps$, representing the coefficient
sequence by its first $40$ terms ($\rho^{40}<10^{-8}$). For each $n$, the sample is assigned to $n$ projected
draws of $\mu$, and we report the left side of \eqref{eq:geometric-total-risk}, which is computable because
$\bbF_P(X_i)=U_i$, averaged over $\nGeoReps$ replications: for fixed $K$, for $K_n=\lceil\sqrt{\log n}\rceil$
($=\nGeoKn$ for every $n$ here), and for $K$ chosen by the minimum and by the tolerance rule
\eqref{eq:tuning-parsimony}, with $256$ validation observations and $256$ reference draws. \new{In
\cref{tab:geometric-example},} for fixed $K$ the error decreases with $n$ towards the projection error $A_K$, and the
best $K$ grows slowly with $n$. The minimizer of the criterion tracks the best fixed $K$; the tolerance rule stays
at $K=\nGeoKtolLarge$ (error $\nGeoErrKtolLarge$ at $n=2048$), because the criterion compares distributions and
hardly sees the late coordinates, whose scale is $\rho^{k-1}$, while the squared error weighs them. The constants
in \eqref{eq:geometric-total-risk} are far from sharp; the example illustrates the \new{convergence, not the size of the bound}.

\begin{table}[ht]
\centering\footnotesize
\setlength{\tabcolsep}{3.5pt}
\caption{\Cref{ex:perturbation}: mean squared rank error $n^{-1}\sum_i\norm{\iK R_i-U_i}^2$ for fixed $K$, for
$K_n=\lceil\sqrt{\log n}\rceil$, and for the dimension $\widehat K$ selected by minimizing the criterion and by the
tolerance rule (mean selected dimension and mean error), over $\nGeoReps$ replications.}
\label{tab:geometric-example}
\begin{tabular}{rccccccccccccc}
\toprule
 & \multicolumn{8}{c}{fixed $K$} & & \multicolumn{2}{c}{minimum} & \multicolumn{2}{c}{tolerance}\\
$n$ & 1 & 2 & 3 & 4 & 5 & 6 & 7 & 8 & $K_n$ & $\widehat K$ & error & $\widehat K$ & error\\
\midrule
64 & 0.0516 & 0.0289 & 0.0265 & 0.0280 & 0.0289 & 0.0294 & 0.0296 & 0.0296 & 0.0265 & 4.2 & 0.0279 & 2.3 & 0.0283\\
128 & 0.0488 & 0.0235 & 0.0187 & 0.0195 & 0.0204 & 0.0208 & 0.0210 & 0.0211 & 0.0187 & 4.8 & 0.0201 & 2.3 & 0.0221\\
256 & 0.0485 & 0.0209 & 0.0143 & 0.0141 & 0.0148 & 0.0153 & 0.0154 & 0.0155 & 0.0143 & 4.9 & 0.0148 & 2.1 & 0.0206\\
512 & 0.0477 & 0.0189 & 0.0109 & 0.0100 & 0.0105 & 0.0109 & 0.0110 & 0.0111 & 0.0109 & 5.4 & 0.0106 & 2.1 & 0.0183\\
1024 & 0.0472 & 0.0180 & 0.0090 & 0.0074 & 0.0077 & 0.0080 & 0.0082 & 0.0083 & 0.0090 & 5.4 & 0.0078 & 2.1 & 0.0169\\
2048 & 0.0467 & 0.0174 & 0.0079 & 0.0057 & 0.0057 & 0.0060 & 0.0062 & 0.0062 & 0.0079 & 5.7 & 0.0061 & 2.0 & 0.0172\\
\bottomrule
\end{tabular}
\space
\end{table}

\section{Real data}
\label{subsec:app-real-data}

\subsection{Heartbeats}

PTB-XL (version 1.0.3) provides ten-second recordings of twelve leads at $500$\,Hz. We convert each record to mV
with the gains and baselines of its header, filter it with a zero-phase second-order Butterworth band-pass filter
from $0.5$ to $40$\,Hz, detect R peaks on the norm of the time derivative of leads I, II and V1--V6 (peaks at least
$0.3$\,s apart and above $0.35$ times its $99$th percentile, each moved to the maximum of the norm of the eight
leads within $\pm20$ samples), cut windows of $600$ samples ($250$ before and $350$ after each peak), and take
the pointwise median over the beats of the record. A record is healthy if its diagnostic statements contain NORM
with likelihood $100$ and no infarction code; we keep the first record of each patient. The construction of the
beats is in the code repository, with a checksum of every raw file used.

The candidate dimensions are $K\in\{1,2,3,4,6,8,12,16,24,32,48,64,96,128\}$, with $1000$ reference draws in the
criterion and the tolerance of \cref{sec:illustration}. \Cref{tab:ecg-references} reports the selection for four
references of \cref{prop:reference-families}: the ball
and cubic references, the product reference with truncated normal coordinates (standard deviation $1/4$ on
$[-1/2,1/2]$) and the radial reference with $\mathrm{Beta}(2,2)$ radius, all with scales $k^{-1}$ ($\lambda_k$ or
$\sqrt{\varsigma_k}$). Every reference selects a small $K$, the full-dimensional assignment is within the
tolerance of the minimum, and the depths of the training beats are strongly rank-correlated with those of the ball
reference.

\begin{table}[ht]
\centering\small
\caption{Heartbeats: dimension selected by the tolerance rule ($K_{\rm tol}$) and minimizing the criterion
($K_{\rm min}$), the tolerance, the criterion at $K=T=\nEcgT$ minus its minimum in units of the tolerance, and the
rank correlation between the depths of the training beats under each reference and under the ball reference.}
\label{tab:ecg-references}
\begin{tabular}{lrrrrr}
\toprule
Reference & $K_{\rm tol}$ & $K_{\rm min}$ & tolerance & $K=T$ & depth corr.\\
\midrule
ball & 4 & 16 & 0.0024 & 0.17 & 1.00\\
cubic & 4 & 16 & 0.0015 & 0.13 & 0.85\\
product, truncated normal coordinates & 4 & 8 & 0.0011 & 0.30 & 0.90\\
radial, Beta(2,2) radius & 6 & 12 & 0.0020 & 0.27 & 0.90\\
\bottomrule
\end{tabular}
\space
\end{table}

\subsection{Gait}

We use the processed vertical ground reaction forces of GaitRec for the right foot and the first trial of each
subject. \Cref{tab:gait-references} repeats \cref{tab:gait} for the four references and adds the permutation test
based on the energy distance between the curves, which uses no transport. \Cref{tab:gait-power} reports rejection
frequencies at level $0.05$ in subsamples of $n$ curves per group drawn without replacement ($\nGaitReps$
replications, $499$ permutations); the size row splits the knee group into two disjoint halves.

\begin{table}[ht]
\centering\small
\caption{Gait: $p$-values for four references, with the energy test on the curves (Energy).}
\label{tab:gait-references}
\begin{tabular}{llrcccc}
\toprule
Reference & Pathology & $\widehat K$ & Ranks & Radial & Signs & Energy\\
\midrule
ball & ankle & 2 & $\le10^{-4}$ & 0.72 & $\le10^{-4}$ & $\le10^{-4}$\\
ball & knee & 2 & $\le10^{-4}$ & 0.072 & $\le10^{-4}$ & $\le10^{-4}$\\
ball & hip & 2 & $\le10^{-4}$ & 0.71 & $\le10^{-4}$ & $\le10^{-4}$\\
ball & calcaneus & 2 & $\le10^{-4}$ & 0.48 & $\le10^{-4}$ & $\le10^{-4}$\\
cubic & ankle & 2 & $\le10^{-4}$ & 0.44 & $\le10^{-4}$ & $\le10^{-4}$\\
cubic & knee & 2 & $\le10^{-4}$ & 0.82 & $\le10^{-4}$ & $\le10^{-4}$\\
cubic & hip & 2 & $\le10^{-4}$ & 0.62 & $\le10^{-4}$ & $\le10^{-4}$\\
cubic & calcaneus & 2 & $\le10^{-4}$ & 0.83 & $\le10^{-4}$ & $\le10^{-4}$\\
product truncated normal & ankle & 2 & $\le10^{-4}$ & 0.36 & $\le10^{-4}$ & $\le10^{-4}$\\
product truncated normal & knee & 2 & $\le10^{-4}$ & 0.50 & $\le10^{-4}$ & $\le10^{-4}$\\
product truncated normal & hip & 2 & $\le10^{-4}$ & 0.77 & $\le10^{-4}$ & $\le10^{-4}$\\
product truncated normal & calcaneus & 2 & $\le10^{-4}$ & 0.27 & $\le10^{-4}$ & $\le10^{-4}$\\
radial beta & ankle & 2 & $\le10^{-4}$ & 0.40 & $\le10^{-4}$ & $\le10^{-4}$\\
radial beta & knee & 2 & $\le10^{-4}$ & 0.028 & $\le10^{-4}$ & $\le10^{-4}$\\
radial beta & hip & 2 & $\le10^{-4}$ & 0.62 & $\le10^{-4}$ & $\le10^{-4}$\\
radial beta & calcaneus & 2 & $\le10^{-4}$ & 0.71 & $\le10^{-4}$ & $\le10^{-4}$\\
\bottomrule
\end{tabular}
\space
\end{table}

\begin{table}[ht]
\centering\small
\caption{Gait: rejection frequencies at level $0.05$ in subsamples of $n$ curves per group, ball reference, with
the dimension selected in each subsample.}
\label{tab:gait-power}
\begin{tabular}{lrrccccc}
\toprule
Pathology & $n$ & mean $\widehat K$ & Ranks & Radial & Signs & MBD & Energy\\
\midrule
ankle & 10 & 1.0 & 0.67 & 0.09 & 0.40 & 0.03 & 0.83\\
ankle & 20 & 1.0 & 0.94 & 0.13 & 0.75 & 0.10 & 1.00\\
ankle & 30 & 1.0 & 1.00 & 0.16 & 0.96 & 0.15 & 1.00\\
knee & 10 & 1.0 & 0.57 & 0.07 & 0.28 & 0.03 & 0.76\\
knee & 20 & 1.0 & 0.76 & 0.08 & 0.57 & 0.07 & 0.98\\
knee & 30 & 1.0 & 0.91 & 0.11 & 0.80 & 0.08 & 1.00\\
hip & 10 & 1.0 & 0.46 & 0.10 & 0.22 & 0.10 & 0.59\\
hip & 20 & 1.0 & 0.78 & 0.14 & 0.57 & 0.19 & 0.94\\
hip & 30 & 1.0 & 0.97 & 0.17 & 0.83 & 0.31 & 1.00\\
calcaneus & 10 & 1.0 & 0.74 & 0.14 & 0.41 & 0.05 & 0.95\\
calcaneus & 20 & 1.0 & 0.91 & 0.18 & 0.71 & 0.19 & 1.00\\
calcaneus & 30 & 1.0 & 1.00 & 0.20 & 0.94 & 0.30 & 1.00\\
none (size) & 10 & 1.0 & 0.04 & 0.05 & 0.00 & 0.05 & 0.05\\
none (size) & 20 & 1.0 & 0.05 & 0.06 & 0.02 & 0.06 & 0.05\\
none (size) & 30 & 1.0 & 0.03 & 0.05 & 0.03 & 0.04 & 0.05\\
\bottomrule
\end{tabular}
\space
\end{table}

\subsection{Software}
\label{subsec:app-software}

All computations use the Python package \texttt{hilbertquantiles}, provided with the paper together with scripts
that reproduce every table and figure. The estimator \texttt{ProjectionQuantiles} fits the optimal assignment at a
fixed or validated $K$, the extension \eqref{eq:assignment-extension} with the longest-path dual described in
\cref{subsec:app-selection-design}, depths, signs, quantile regions and quantile curves; the function
\texttt{rank\_test} computes the tests of \cref{subsec:real-gait}; product and radial references are available for
any coordinate or radius law. The quantile curves of \cref{fig:directions} use
the continuous cyclically monotone interpolation of the assignment of \cite{Hallin2021AOS}, which agrees with the
assignment at the grid points. \Cref{fig:directions} evaluates it at the points $r_\tau v$, where $r_\tau$ is the
radius of the central ball of reference content $\tau$, computed from $50{,}000$ draws of $\mu_K$.

\end{document}